\pdfoutput=1
\newif\iffull\fulltrue
\ifdefined\SUBMISSION\fullfalse\fi

\documentclass[sigconf]{aamas}
\usepackage{balance}

\doi{}

\usepackage{booktabs}
\usepackage{amsmath}
\usepackage{graphicx}
\usepackage{xspace}

\makeatletter
\gdef\@copyrightpermission{
  \begin{minipage}{0.2\columnwidth}
   \href{https://creativecommons.org/licenses/by/4.0/}{\includegraphics[width=0.90\textwidth]{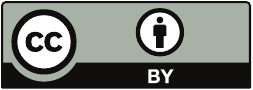}}
  \end{minipage}\hfill
  \begin{minipage}{0.8\columnwidth}
   \href{https://creativecommons.org/licenses/by/4.0/}{This work is licensed under a Creative Commons Attribution International 4.0 License.}
  \end{minipage}
  \vspace{5pt}
}
\makeatother

\setcopyright{ifaamas}
\acmConference[AAMAS 2027]{Proc.\@ of the 26th International Conference
on Autonomous Agents and Multiagent Systems (AAMAS 2027)}{3--7 May 2027}{Hanoi, Vietnam}{M.~Baldoni, F.~Fang, W.~Yeoh, N.~Yorke-Smith (eds.)}
\copyrightyear{2027}
\acmYear{2027}
\acmDOI{}
\acmISBN{}
\acmSubmissionID{542}
\submissionType{Research Paper Track}

\newcommand{\suppurl}{\url{https://github.com/bro789/h1b-weighted-lottery}}
\newcommand{\appref}[1]{\iffull Appendix~\ref{#1}\else the supplement\fi}
\newcommand{\Rf}{\textsf{R-first}\xspace}
\newcommand{\Af}{\textsf{A-first}\xspace}
\newcommand{\E}{\mathbb{E}}
\renewcommand{\Pr}{\mathbb{P}}
\newcommand{\tauR}{\tau_{\mathsf R}}
\newcommand{\tauA}{\tau_{\mathsf A}}
\newcommand{\cR}{c_{\mathsf R}}
\newcommand{\cA}{c_{\mathsf A}}
\newcommand{\CR}{C_{\mathsf R}}
\newcommand{\CA}{C_{\mathsf A}}
\newcommand{\sR}{\mathsf R}
\newcommand{\sA}{\mathsf A}

\title[Buying Tickets with Wages]{Buying Tickets with Wages: Equilibrium and Computation in the Weighted H-1B Lottery}

\author{Keyi Li}
\orcid{0009-0000-5870-5538}
\affiliation{\institution{Software College, Northeastern University}\city{Shenyang}\country{China}}
\email{likeyiwh@gmail.com}
\author{Yihao He}
\orcid{0009-0002-8163-8200}
\affiliation{\institution{Software College, Northeastern University}\city{Shenyang}\country{China}}
\email{hg221008@163.com}
\author{Quanyi Li}
\orcid{0009-0004-4085-581X}
\affiliation{\institution{Software College, Northeastern University}\city{Shenyang}\country{China}}
\email{lqy18540034783@163.com}

\begin{abstract}
From 2026 the U.S.\ allocates H-1B visas by a \emph{weighted} lottery: a beneficiary whose offered wage meets
occupational wage level IV, III, II or I enters the pool 4, 3, 2 or 1 times, draws are without
replacement, and the two-round structure that reserves 20,000 visas for U.S.\ advanced-degree holders is kept.
Employers therefore buy lottery tickets with wage premia that are paid only if they win.
We study the resulting game as a multi-prize lottery contest.
(i) In a single weighted draw in the large market, pay-if-win premia make upgrades strategic complements, as
in winner-pay contests, whereas up-front fees would make them substitutes at current competition. Equilibria are
Pareto-ranked for employers, identical employers can be caught in a wage rat race, and premia dissipate at
most $3/4$ of a winner's value. The advanced-degree round partly turns complements into substitutes.
(ii) Holding wages fixed, weighting lowers advanced-degree selections whenever their wage levels are
stochastically lower, undoing about half of what the 2019 reversal of the round order engineered.
(iii) Extending classical sampling results to two rounds, we compute selection probabilities exactly and find
that the regulator's headline figures, unlike its simulation, overstate the level-IV chance by 8.6 points.
(iv) Calibrated to USCIS data, strategic wage upgrading erodes 4--59\% of the rule's selection on current wages,
depending on employer surplus, while raising paid wages and the value of selected hires. In our experiments,
no-regret learners reach the computed equilibria.
\end{abstract}


\begin{document}
\maketitle

\section{Introduction}

Every spring, U.S.\ employers register foreign workers for 85,000 new H-1B visas: 65,000
``regular'' visas and 20,000 reserved for holders of U.S.\ master's or higher degrees. Demand
exceeds supply roughly threefold, with about 339,000 eligible beneficiaries for 118,660 selections in fiscal
year (FY) 2026~\cite{uscis2026registration}. Until 2025 the selection was a uniform lottery.
A final rule of the Department of Homeland Security (DHS), effective February 2026, replaced it by a
\emph{weighted} lottery~\cite{dhs2025weighted}. Each unique beneficiary is entered once, twice, three or
four times according to the highest Occupational Employment and Wage Statistics (OEWS) wage level I--IV
that the offered wage meets. Entries of a selected beneficiary are removed, so sampling is \emph{without
replacement}. The rule keeps the two-round order introduced in 2019: first the regular cap is drawn from
everybody, then the advanced-degree exemption from the remaining advanced-degree holders.

The rule's stated aim is to favor ``higher-skilled and higher-paid'' workers. But the wage level is a
choice: an employer can raise the offered wage to the next level's prevailing wage and thereby
\emph{buy tickets}. The regulator's regulatory impact analysis (RIA) assumes that ``companies will keep
their current wage rates'' and pools the two rounds into one draw ``for simplicity''. Stating that
``weighted probabilities without replacement are not tractable to compute explicitly'', it estimates them by
Monte Carlo simulation~\cite{dhs2025weighted}. A policy brief of the Penn Wharton Budget Model (PWBM) estimates
that occupational reclassification by individual employers could undo 42\% of the rule's compensation
gain. The brief leaves aside the ``crowding'' that arises when many employers respond at
once~\cite{pwbm2026reclass}. This paper models that crowding as a game.

\paragraph{The mechanism as a contest.}
Structurally, the new rule is a \emph{lottery contest} in the tradition of Tullock~\cite{tullock1980efficient}:
players buy tickets and winners are drawn with probability proportional to tickets. Three features
distinguish it from the classic model and from the nested multi-prize lottery contests of Clark and
Riis~\cite{clark1996multi} and Fu and Lu~\cite{fu2009beauty,fu2012micro}.
(a) Investment is \emph{discrete}, with four levels and fixed ticket counts, and its cost is
registrant-specific because it depends on the wage already offered.
(b) The cost is \emph{paid only if the registrant wins}: the premium is a wage paid to a hired
worker, whereas efforts in standard contests are sunk.
(c) Prizes are allocated in \emph{two rounds with a reserve}, whose order is itself a design
variable~\cite{pathak2025immigration}.
The market is also large, with hundreds of thousands of players.

\paragraph{Contributions.}
\emph{(1) Computation (Sections~\ref{sec:compute} and~\ref{sec:algo}).} For a single round, the inclusion
probabilities of weighted sampling without replacement have a classical integral
representation~\cite{rosen1997sampling,fog2008calculation} and a classical large-population
limit~\cite{rosen1972asymptotic,hajek1981sampling}. We extend both, via exponential clocks, to the two-round rule:
every selection probability is a rational number computable in polynomial time, and the large-market limit
$1-e^{-w\tau_d}$ is explicit up to two scalar roots. The RIA's own simulation is accurate, but its headline
probabilities are a linear approximation: the level-IV probability is 52.6\%, not 61.2\%. All large-market
equilibria of a single draw can be enumerated by a sweep over the clock axis, and a nested, heuristic sweep handles
the two-round rule.

\emph{(2) The reserve and weighting (Section~\ref{sec:rounds}).} In the large market an advanced-degree
registrant behaves like a regular one with an additive head start in clock time. This yields a
one-line proof that processing the regular cap first maximizes advanced-degree selections for
\emph{any} weights, generalizing (in the large market) a result of Pathak, Rees-Jones and
S\"onmez~\cite{pathak2025immigration}.
Conversely, weighting reduces advanced-degree selections whenever their wage-level distribution is
first-order stochastically lower, as it is in the data. On FY2026 figures, weighting costs advanced-degree
holders about 2,300 selections a year, half of what the 2019 reversal gained them. This is an unintended,
``coincidental'' consequence in the sense of~\cite{pathak2025immigration}.

\emph{(3) The wage-level game (Section~\ref{sec:game}).} Our central results concern the game among employers,
mostly for a single weighted draw (the RIA's pooled model, or round~1 of the current rule).
In the large market each registrant is a price-taker: it faces the others only through a one-dimensional
aggregate, the \emph{market clock}.
Because premia are paid only upon winning, a registrant compares levels by the \emph{ratio} of their winning odds.
This ratio rises as competition stiffens, so upgrades are strategic complements, as in winner-pay Tullock
contests~\cite{yates2011winner}. In the large-market limit, this complementarity survives discrete ticket menus and
many prizes drawn without replacement. With premia paid up front instead, the same lottery would make upgrades among regular registrants
strategic \emph{substitutes} at the FY2026 level of competition.
Complementarity yields smallest and largest equilibria, which are Pareto-ranked for employers (the lowest-wage
equilibrium is best for all of them) and reached by monotone best-response dynamics. Even identical employers
can have multiple equilibria, including a wage \emph{rat race} in which everybody pays more and nobody's odds
improve. The advanced-degree round partially reverses the complementarity. Wage premia dissipate at most
$3/4$ of a winner's value in every market, and at most $1-(1-(1-q)^{1/4})/q$ in a single large draw
($70.8\%$ at the current selection rate $q$).

\emph{(4) Evidence (Section~\ref{sec:exp}).} Calibrated to USCIS and RIA data, our solver finds a single
equilibrium in every scenario. Strategic upgrading erodes 4--59\% of the rule's skill-selection effect,
depending on employer surplus and on how wage premia are measured. Hedge and EXP3 learners, the latter observing
only their own lottery outcomes, converge to the computed equilibrium.

\paragraph{Related work.}
\emph{Lottery contests.} Existence and uniqueness of pure equilibria in Tullock contests are
classic~\cite{szidarovszky1997existence,cornes2005asymmetric,yamazaki2008existence}. Multiple-prize and nested
versions are studied
in~\cite{berry1993rent,clark1996multi,fu2009beauty,fu2012micro,fu2014reverse,fu2022existence,fu2023uniqueness},
large contests in~\cite{olszewski2016large}, discrete Tullock contests in~\cite{bilo2025discrete}, and
computational aspects in~\cite{he2024complexity,ghosh2023brd}. Winner-pay contests and contests with
reimbursement~\cite{kaplan2003innovative,matros2009tullock,yates2011winner} also let costs depend on winning,
but with continuous bids and a single prize. Siegel's all-pay contests~\cite{siegel2009allpay} allow costs that
differ between winners and losers, and Morgan~\cite{morgan2000financing} studies lotteries in which players buy
tickets. In Dixit's analysis~\cite{dixit1987strategic} of sunk-effort contests, whether effort responds to a
rival's effort as a complement or a substitute depends on who is the favorite. In a winner-pay Tullock contest,
by contrast, the best response $x=-X+\sqrt{X^2+Xv}$ to rivals' total bid $X$ increases in $X$ for every player,
so pay-if-win costs already make bids complements there. Our setting combines pay-if-win costs with a discrete, type-specific
ticket menu, many identical prizes drawn without replacement, and a reserve. In the large market it becomes an
aggregative game with a one-dimensional aggregate, the clock. This aggregate produces both the strategic
complementarity and the tractability we exploit. Without it, deciding whether a Tullock contest with finitely many
players and continuous efforts has a pure equilibrium can be NP-complete~\cite{he2024complexity}.
\emph{Lottery and reserve design.} Pathak et al.~\cite{pathak2025immigration} show that the order in which the
reserve is processed changes substantially who is selected, and Dur et al.~\cite{dur2018reserve} prove the
corresponding precedence-order comparisons for fixed priorities in finite markets. Our Proposition~\ref{prop:order}
extends the comparison to weighted lotteries in the large market. Continuum models in which a lottery number acts
as an i.i.d.\ score are standard in market design~\cite{ashlagi2019assigning,arnosti2020design,arnosti2023lottery}.
Our clocks are the weighted analogue and play the role of market-clearing cutoffs in the supply-and-demand
framework of Azevedo and Leshno~\cite{azevedo2016supply}. The weighted H-1B rule has been evaluated by simulation holding behavior
fixed~\cite{dhs2025weighted,pwbm2026projected,sparber2026weighting} and with individual
reclassification~\cite{pwbm2026reclass}. Fees are analyzed in~\cite{borjas2026wagegap}, and the uniform lottery
has served as a natural experiment for the effects of H-1B visas on firms~\cite{doran2022effects}. We know of no prior
game-theoretic analysis of the rule. A weighted lottery with wage premia is a partial pricing mechanism whose ``price'' goes to
workers (on prices vs.\ lotteries, see~\cite{condorelli2013market,hartline2008optimal,akbarpour2024redistributive}).
\emph{Sampling.} Weighted sampling without replacement is successive (Plackett--Luce)
sampling~\cite{plackett1975analysis}. Its representation by exponential keys underlies order
sampling~\cite{rosen1997sampling} and reservoir algorithms~\cite{efraimidis2006weighted}. The integral
representation of Wallenius' distribution~\cite{fog2008calculation} is the single-round case of our
Theorem~\ref{thm:exact}.
\emph{Complementarities and learning.} We use lattice methods~\cite{tarski1955lattice,topkis1978minimizing,milgrom1994monotone,vives1990nash}
and the learning results of~\cite{milgrom1990rationalizability}. Our game is aggregative in the sense of
Acemoglu and Jensen~\cite{acemoglu2013aggregate}, with the clock as the aggregate, and Theorem~\ref{thm:lattice} is
an instance of monotone comparative statics in such games. These tools are standard. New here are complementarity
for discrete ticket menus and many prizes drawn without replacement, its reversal under up-front fees and by the
reserve, and the results on order and weighting.

\section{The Rule and the Model}\label{sec:model}

Table~\ref{tab:scope} lists the setting in which each result holds.

\begin{table}[t]
\caption{Scope of the results. ``Large'': large-market limit; ``single'': one weighted draw (the RIA's pooled
model, or round~1 of \Rf); levels are fixed in Sections~\ref{sec:compute}--\ref{sec:rounds} and chosen in
Section~\ref{sec:game}.}
\label{tab:scope}
\small
\setlength{\tabcolsep}{4pt}
\begin{tabular}{lll}
\toprule
result & market & rounds\\
\midrule
Thm.~\ref{thm:exact} (exact computation) & finite & both\\
Props.~\ref{prop:lm}, \ref{prop:order} (limit, order) & large & both\\
Prop.~\ref{prop:coinc} (coincidental loss) & finite; large & \Rf; \Af\\
Thm.~\ref{thm:lattice}, Props.~\ref{prop:multi}, \ref{prop:unique} & large & single\\
Prop.~\ref{prop:sunk} (up-front premia) & large & single\\
Thm.~\ref{thm:dissip}, bound $1-w_b/w_\ell$ & any & any\\
Thm.~\ref{thm:dissip}, tight bound; Prop.~\ref{prop:poa} & large & single\\
Prop.~\ref{prop:static}(a) (static projection) & large & single\\
Prop.~\ref{prop:algo} (all equilibria) & large & single\\
\bottomrule
\end{tabular}
\end{table}

\paragraph{The rule.} We summarize 8 CFR 214.2(h)(8)(iii)(A) as amended~\cite{dhs2025weighted}.
Registrations are grouped by unique beneficiary. Each beneficiary is assigned the highest OEWS level
$\ell\in\{1,2,3,4\}$ that the proffered wage equals or exceeds (with several worksites or several
registrations, the \emph{lowest} such level) and enters the pool $w_\ell=\ell$ times. We state results for
general weights $w_1<\dots<w_L$ over $L$ levels; the rule has $L=4$ and $w_\ell=\ell$. USCIS first selects
$\CR$ beneficiaries from all registrants, then $\CA$ beneficiaries from the remaining advanced-degree
registrants (\Rf). Before FY2020 the reserve was processed first (\Af), and we analyze both.
Each round is a sequence of draws. Each draw picks a remaining eligible beneficiary with probability
proportional to its entries, and selected beneficiaries leave the pool. $\CR,\CA$ are the numbers
``projected as needed'' to fill 65,000 and 20,000 visas. A selected employer must pay at least the
registered level's prevailing wage, and petitions that lower the wage are denied.

\paragraph{Registrants.} A finite set $N$ of registrants (beneficiary--employer pairs), $|N|=n$, is
partitioned into regular ($\sR$) and advanced-degree ($\sA$) registrants. Registrant $i$ has a
\emph{base level} $b_i$ (the level its current wage meets), a value $v_i>0$ of a successful hire, and
premia $0=k_i(b_i)\le k_i(b_i+1)\le\dots\le k_i(L)$ for registering at higher levels. It chooses
$\ell_i\in\{b_i,\dots,L\}$ and obtains
\begin{equation}\label{eq:payoff}
u_i(\ell)=P_i(\ell,\ell_{-i})\,\bigl(v_i-k_i(\ell_i)\bigr),
\end{equation}
where $P_i$ is its selection probability. The premium is paid only upon selection (pay-if-win).
Only relative quantities matter: if values and premia are both scaled by the length of the employment
spell, choices are unchanged. We also allow an outside option $\ell_i=0$ (not registering, payoff $0$) with a
registration fee $f\ge0$ paid by registrants. With $f=0$, as in our theory, everybody registers. In a finite
market, an equilibrium is a (possibly mixed) Nash equilibrium of the game with payoffs~\eqref{eq:payoff}.

\paragraph{Clocks.} Throughout we use the following representation, the continuous-time version of the
exponential-key trick~\cite{efraimidis2006weighted,rosen1997sampling}.
\begin{lemma}[Exponential clocks]\label{lem:clocks}
Let $E_i$ be i.i.d.\ $\mathrm{Exp}(1)$ and $X_i=E_i/w_{\ell_i}$. (a) A single weighted draw of $C$ out of
$S$ selects, in distribution, the $C$ registrants of $S$ with the smallest clocks $X_i$, in increasing order.
(b) Under \Rf the first round selects the $\CR$ smallest clocks overall and the second round the $\CA$
smallest clocks among the remaining $\sA$ registrants. (c) Under \Af, the first round selects the $\CA$
smallest clocks in $\sA$; with $\tau_1$ its largest selected clock, the second round selects the $\CR$
smallest among $\{X_j:j\in\sR\}\cup\{X_j-\tau_1:j\in\sA \text{ unselected}\}$.
(d) Consequently, $i$'s selection probability $P_i(w)$, as a function of its own weight $w\ge0$ (extended beyond
the menu) with all other choices fixed, is increasing and concave, with $P_i(0)=0$.
\end{lemma}
Part (a) is the race of independent exponential clocks, and (b) and (c) follow from memorylessness.
For (d), note that for every registrant $i$ there is a random threshold $T_i$, determined by the other
registrants' clocks only, such that $i$ is selected iff $X_i<T_i$. Hence
$P_i=\E[1-e^{-w_{\ell_i}T_i}]$ is increasing and \emph{concave} in $i$'s own weight
(\appref{app:proofs}).

\section{Computing Selection Probabilities}\label{sec:compute}

\begin{theorem}\label{thm:exact}
For integer weights bounded by $w_{\max}$, the selection probability of every registrant under \Rf and
\Af is a rational number computable in time polynomial in $n$ and $w_{\max}$. For a single round,
\begin{equation}\label{eq:integral}
P_i=\int_0^1 w_i x^{w_i-1}\,\Pr\Bigl[\textstyle\sum_{j\ne i}B_j(x)\le C-1\Bigr]\,dx,
\end{equation}
where the $B_j(x)$ are independent $\mathrm{Bernoulli}(1-x^{w_j})$ variables and the probability is a
polynomial in $x$ with integer coefficients of degree at most $w_{\max}n$.
\end{theorem}
\begin{proof}[Proof sketch]
By Lemma~\ref{lem:clocks}, $i$ is selected iff fewer than $C$ others have clocks below $X_i$. Conditioning
on $X_i=t$ and substituting $x=e^{-t}$ gives~\eqref{eq:integral}. A dynamic program over registrants that
tracks the count of clocks below $t$, truncated at $C$, produces the polynomial, and each monomial
integrates to a rational. For two rounds, we condition in addition on the round-1 threshold $s$. The
integrand becomes a bivariate polynomial in $(e^{-s},e^{-t})$ tracking two counts (\appref{app:proofs}).
\end{proof}
Per class of registrants with a common weight and degree (at most $2L$ classes), the single-round DP takes
$O(w_{\max}n^2C)$ arithmetic operations and the two-round one $O(w_{\max}^2n^3\CR\CA)$ per pair of classes (for the
target and for the registrant at the round-1 threshold), on integers of polynomial
bit length. The bounds are pseudo-polynomial in the weights, which are at most $4$ under the rule. At full scale we
evaluate~\eqref{eq:integral} numerically and use the large-market limit.
The single-round integral is the inclusion probability of successive sampling, known from order
sampling~\cite{rosen1997sampling} and the multivariate Wallenius distribution~\cite{fog2008calculation}.
Theorem~\ref{thm:exact} extends it to both two-round orders, and integer weights make the computation exact
and polynomial. When registrants fall into $K$ classes (level $\times$ degree, $K\le 8$), a simpler exact
algorithm is a dynamic program over the vector of remaining counts per class, with $\prod_k(n_k+1)$ states.
By exchangeability, $P=\E[\text{selected in class }k]/n_k$. We use this program to validate the quadrature,
the large-market limit and the simulators.

\paragraph{Large market.} Consider a sequence of markets with $n\to\infty$ in which the masses
$m_{d\ell}$ of registrants of degree $d$ at level $\ell$ and the quotas $\cR=\CR/n$, $\cA=\CA/n$ are fixed.
\begin{proposition}\label{prop:lm}
A registrant of degree $d$ at level $\ell$ is selected with probability converging to
$1-e^{-w_\ell\tau_d}$, where under \Rf the \emph{market clocks} $(\tauR,\tauA)$ (deterministic cutoffs for the
individual clocks $X_i$; ``clocks'' for short) are the unique solution of
\begin{align}
&\textstyle\sum_{d,\ell}m_{d\ell}\bigl(1-e^{-w_\ell\tauR}\bigr)=\cR, \label{eq:rfirst}\\
&\textstyle\sum_{\ell}m_{\sA\ell}\bigl(e^{-w_\ell\tauR}-e^{-w_\ell\tauA}\bigr)=\cA,\nonumber
\end{align}
and under \Af, $\tauA=\tauR+\delta$ with
$\sum_\ell m_{\sA\ell}(1-e^{-w_\ell\delta})=\cA$ and
$\sum_\ell m_{\sR\ell}(1-e^{-w_\ell\tauR})+\sum_\ell m_{\sA\ell}e^{-w_\ell\delta}(1-e^{-w_\ell\tauR})=\cR$.
This assumes excess demand: $\cR+\cA<\sum m$, and the advanced mass left for the reserve round exceeds $\cA$.
Otherwise every eligible advanced registrant is selected and $\tauA=\infty$.
\end{proposition}
Both left-hand sides are strictly increasing, so the clocks are found by bisection. For a single round,
$1-e^{-w\tau}$ is the classical limit of successive sampling~\cite{rosen1972asymptotic,hajek1981sampling}, and the
two-round equations are new. In the uniform lottery $w\equiv1$, \eqref{eq:rfirst} recovers the proportional
formulas of~\cite{pathak2025immigration}.

\begin{figure}[t]
\centering
\includegraphics[width=0.7\columnwidth]{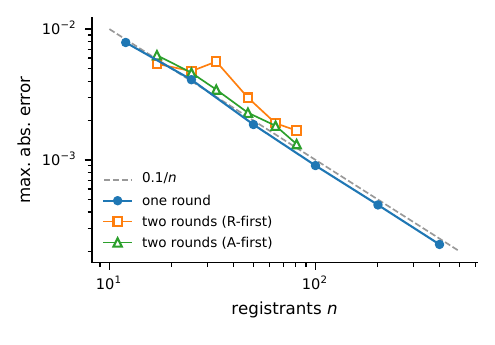}
\caption{Maximal error of the large-market formula vs.\ the exact dynamic program.}
\label{fig:e1}
\end{figure}

\paragraph{Accuracy, and the RIA revisited.}
The regulator's headline level-IV probability of 61.2\% is 52.6\% when computed exactly.
Figure~\ref{fig:e1} shows that the maximal error of the large-market formula against the exact dynamic
program decays as $\approx0.09/n$ for one round. For two rounds, a vectorized version of the exact DP reaches
$n=81$, and $n$ times the error stays between $0.09$ and $0.19$. At full scale, Monte Carlo agrees with the
large-market formula (Section~\ref{sec:rounds}). Table~\ref{tab:dhs} revisits the RIA's Table~13, a pooled draw of 94,900 beneficiaries
from 320,711 with the historical level mix~\cite{dhs2025weighted}. We evaluate~\eqref{eq:integral} numerically at
full scale, by FFT convolution and Gauss--Legendre quadrature (\appref{app:exp}). The result agrees with the large-market formula to $3\cdot10^{-7}$ and with the RIA's own
Monte Carlo counts (its line~F) to within 52 selections per level. The RIA's \emph{stated} probabilities
(line~D, $p_\ell=\ell C/\sum_j w_j$, which a footnote calls an approximation), however, are linear: the expected
number of a beneficiary's
entries hit in $C$ draws with replacement, which ignores that a beneficiary can be selected only once. Saturation at the top
means that a level-IV beneficiary has 3.09 (not 4) times the chance of a level-I one: the rule's headline effects on
levels I and IV are overstated by 6 and 29 percentage points of relative change. The RIA's downstream projections
of visas and wages (its Tables~14--15) use its simulation, so the correction concerns the reported probabilities,
not those projections.

\begin{table}[t]
\caption{Selection probabilities (\%) in the RIA's pooled scenario (94,900 of 320,711; uniform
29.59\%). ``RIA'': linear approximation reported in the RIA; ``exact'':
numerical evaluation of~\eqref{eq:integral}; in parentheses, change relative to the uniform lottery.}
\label{tab:dhs}
\small
\begin{tabular}{lcccc}
\toprule
 & level I & level II & level III & level IV\\
\midrule
RIA & 15.29 ($-48\%$) & 30.58 ($+3\%$) & 45.87 ($+55\%$) & 61.16 ($+107\%$)\\
exact & 17.00 ($-43\%$) & 31.12 ($+5\%$) & 42.83 ($+45\%$) & 52.55 ($+78\%$)\\
\bottomrule
\end{tabular}
\end{table}

\section{Weighting Meets the Reserve}\label{sec:rounds}

Drawing the regular cap first, as since 2019, was meant to raise advanced-degree selections. This section
shows why it does, and why weighting undoes about half of that gain.
Proposition~\ref{prop:lm} says that, in the large market, an advanced-degree registrant at level $\ell$ is
selected with probability $1-e^{-w_\ell(\tauR+\delta)}$, where $\delta=\tauA-\tauR$: it behaves like
a regular registrant with a \emph{head start} $\delta$ in clock time, equivalently with its weight
multiplied by $\tauA/\tauR$. The head start is what the reserve buys, and its size depends on the order.

\begin{proposition}[Order]\label{prop:order}
For any masses $(m_{d\ell})$ with $\sum_\ell m_{\sR\ell}>0$, any $\cR>0$ and any positive weights, if the reserve round
does not exhaust the advanced-degree pool under either order, the large-market number of advanced-degree
selections is strictly larger under \Rf than under \Af.
\end{proposition}
\begin{proof}
Summing the equations of Proposition~\ref{prop:lm}, both orders satisfy
\[
\textstyle\sum_\ell m_{\sR\ell}\bigl(1-e^{-w_\ell\tauR}\bigr)+\sum_\ell m_{\sA\ell}\bigl(1-e^{-w_\ell(\tauR+\delta)}\bigr)=\cR+\cA .
\]
For fixed $\delta$ this pins down $\tauR(\delta)$, decreasing in $\delta$. The number of advanced-degree
selections, $\cR+\cA-\sum_\ell m_{\sR\ell}(1-e^{-w_\ell\tauR(\delta)})$, is therefore increasing in
$\delta$. The head start $\delta$ solves
\begin{align*}
&\textstyle\sum_\ell m_{\sA\ell}e^{-w_\ell\tauR}\bigl(1-e^{-w_\ell\delta}\bigr)=\cA && \text{under \Rf},\\
&\textstyle\sum_\ell m_{\sA\ell}\bigl(1-e^{-w_\ell\delta}\bigr)=\cA && \text{under \Af}.
\end{align*}
Both left-hand sides are increasing in $\delta$; under \Rf this uses that $\tauR(\delta)$ is decreasing, so
$e^{-w_\ell\tauR(\delta)}$ increases with $\delta$. Since $e^{-w_\ell\tauR}<1$, the \Rf left-hand side lies strictly
below the \Af one at every $\delta$, so the \Rf head start is strictly larger.
\end{proof}
With $w\equiv1$ this is the comparison of the ``unreserved-initiated'' and ``reserved-initiated'' rules
in~\cite{pathak2025immigration}, where it holds in finite markets. With weights, the finite-market version is
open. The exact DP finds no counterexample in 357 random instances with up to 41 registrants (\appref{app:exp}).

\begin{proposition}[Coincidental consequence]\label{prop:coinc}
Fix all levels. Suppose the level distribution of $\sA$ registrants is first-order stochastically dominated by that
of $\sR$ registrants, and $|\sA|\ge\CR+\CA$. Then, for every finite market, the expected number of
advanced-degree selections under the weighted \Rf lottery is at most that under the uniform \Rf lottery.
The same holds for \Af in the large market. Both inequalities are strict when the domination is strict and
round~1 is nondegenerate ($0<\CR<n$, distinct weights).
\end{proposition}
\begin{proof}[Proof sketch]
Under \Rf the second round selects exactly $\CA$ advanced-degree registrants in both lotteries, so only
round~1 matters. There, $P_i$ depends on $i$ only through $w_{\ell_i}$ and is increasing in it; the
$\sA$ average of an increasing function is at most the population average, which equals $\CR/n$, the uniform
probability. For \Af, the remaining $\sA$ mass $m_{\sA\ell}e^{-w_\ell\delta}$ is likelihood-ratio lower than
$m_{\sA\ell}$ and thus still dominated.
\end{proof}

\begin{figure}[t]
\centering
\includegraphics[width=0.68\columnwidth]{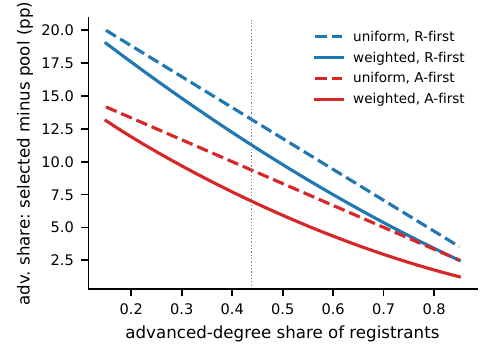}
\caption{Advanced-degree share of selections minus share of registrants (FY2026 calibration, levels fixed).
Dotted: FY2026 composition.}
\label{fig:e2}
\end{figure}

The hypothesis holds in the data: among cap-subject petitions in FY2020--24, the cumulative shares at levels
I, $\le$II and $\le$III are 36\%, 86\% and 96\% for advanced-degree beneficiaries, against 20\%, 81\% and 94\% for
the others (RIA Table~12). We calibrate the
advanced-degree share of FY2026 registrants (43.8\%) so that the uniform \Rf lottery reproduces the
57\% advanced-degree share among FY2026 selections. The advanced-degree pool (148,000) then exceeds
$\CR+\CA$ (118,660), as Proposition~\ref{prop:coinc} requires. Holding levels fixed, the weighted rule
selects 65,327 rather than 67,636 advanced-degree beneficiaries (Table~\ref{tab:rounds}). This loss of
2,309 selections (about 1,650 visas at the 85,000 scale) is half of the 4,579 selections that the 2019 order
reversal gains in our model on FY2026 composition, the ``engineered'' effect documented by
Pathak et al.~\cite{pathak2025immigration}. Monte Carlo at full scale agrees (65,313). Figure~\ref{fig:e2} shows that
both effects hold for every advanced-degree share, with the within-degree level mixes fixed. The advantage that the reserve gives advanced-degree holders (the gap between their
share of selections and of registrants) is always larger under \Rf than under \Af (Proposition~\ref{prop:order}),
and weighting always shrinks it (Proposition~\ref{prop:coinc}).

\begin{table}[t]
\caption{Advanced-degree selections, FY2026 calibration (339,000 registrants, 118,660 selections, levels
fixed). Last columns: large-market selection probability of level-I and level-IV registrants.}
\label{tab:rounds}
\small
\begin{tabular}{llrrrr}
\toprule
lottery & order & adv.\ sel. & share & $P_{\sR1}$/$P_{\sR4}$ & $P_{\sA1}$/$P_{\sA4}$\\
\midrule
uniform & \Rf & 67,636 & 57.0\% & 26.8/26.8 & 45.6/45.6\\
uniform & \Af & 63,057 & 53.1\% & 29.2/29.2 & 42.5/42.5\\
weighted & \Rf & 65,327 & 55.1\% & 15.1/48.0 & 28.5/73.8\\
weighted & \Af & 60,247 & 50.8\% & 16.7/51.9 & 25.9/69.8\\
\bottomrule
\end{tabular}
\end{table}

\section{Equilibrium}\label{sec:game}

We now let registrants choose levels. We work in the large market, where a registrant's probability
depends on the others only through its clock: a degree-$d$ registrant choosing $\ell$ is selected with
probability $1-e^{-w_\ell\tau_d}$, and $(\tauR,\tauA)$ solve Proposition~\ref{prop:lm} at the masses induced by the
choices. A \emph{type} is $\theta=(d,b,v,k)$. A population with finitely many types, each of positive mass,
plays a (possibly mixed) population profile. An \emph{equilibrium} is a profile in which every type chooses a
maximizer of $(1-e^{-w_\ell\tau_d})(v-k(\ell))$ at the clocks the profile induces. We use the large market
to approximate the finite game (cf.~\cite{kalai2004large,olszewski2016large}). Proposition~\ref{prop:lm} gives
convergence of selection probabilities, and Section~\ref{sec:exp} checks numerically that the computed equilibrium
is an approximate equilibrium of the finite lottery and that learners on the finite lottery reach it.
Existence follows from Kakutani's theorem, as in large nonatomic
games~\cite{schmeidler1973equilibrium,mascolell1984theorem,carmona2009existence}, because the clocks are continuous
in the profile
(\appref{app:proofs}).

\begin{lemma}[Single crossing]\label{lem:sc}
For $\ell<\ell'$, the odds ratio
\[
R_{\ell\ell'}(\tau)=\frac{1-e^{-w_\ell\tau}}{1-e^{-w_{\ell'}\tau}}
\]
increases strictly from $w_\ell/w_{\ell'}$ to $1$ on $(0,\infty)$. For levels with $v>k(\ell')\ge k(\ell)$,
a type prefers $\ell'$ to $\ell$ at clock $\tau$ iff $\rho:=(v-k(\ell'))/(v-k(\ell))>R_{\ell\ell'}(\tau)$. Hence best responses are nonincreasing in the own clock
and, if premia do not depend on $v$, nondecreasing in $v$ (strong set order).
\end{lemma}
A lower clock means fiercer competition and a larger ratio between the odds of four tickets and one ticket.
This ratio tends to $4$ as $\tau\to0$ and to $1$ as $\tau\to\infty$. The monotonicity is specific to
pay-if-win premia:
\begin{proposition}[Premia paid up front]\label{prop:sunk}
Suppose instead that the cost of level $\ell$ is paid whether or not the registrant wins, for example as a
level-dependent registration fee, so a type's payoff is $(1-e^{-w_\ell\tau})v-k(\ell)$. For $\ell<\ell'$ the gain from upgrading,
$v\,(e^{-w_\ell\tau}-e^{-w_{\ell'}\tau})$, increases in $\tau$ below
$\tau^*_{\ell\ell'}=\ln(w_{\ell'}/w_\ell)/(w_{\ell'}-w_\ell)$ and decreases above it. Upgrades by others, which lower
the clock, are therefore strategic substitutes when $\tau<\tau^*_{\ell\ell'}$ and complements when $\tau>\tau^*_{\ell\ell'}$.
\end{proposition}
With weights $1,\dots,4$ the smallest threshold is $\tau^*_{34}=\ln(4/3)\approx0.29$. In the FY2026 calibration of
Section~\ref{sec:exp} the regular clock lies between $0.10$ and $0.16$. More strongly, since levels only move up
from base, no profile in which everybody registers can push the regular clock above its all-base value, $0.164$,
which is below every threshold. With up-front costs, upgrades among regular registrants would thus be strategic
substitutes over the whole feasible range, the opposite of what pay-if-win premia imply. Pricing tickets through
registration fees would also send the payment to the government rather than to workers.

\paragraph{Strategic complements.} In a single weighted draw (the pooled model of the RIA, or \Rf restricted to regular
registrants), raising any registrant's level raises aggregate hazard and \emph{lowers} the clock. By
Lemma~\ref{lem:sc} this makes every other registrant weakly more willing to raise its own level.
\begin{theorem}\label{thm:lattice}
In a single weighted draw: (a) there are equilibria with a largest clock $\bar\tau$ and a smallest clock
$\underline\tau$, both in pure population strategies, and every equilibrium clock lies in
$[\underline\tau,\bar\tau]$; (b) every registrant weakly prefers the $\bar\tau$ equilibrium, in which levels are lowest, to any other
equilibrium; (c) population best-response dynamics started from base levels raise levels monotonically and converge
to the $\bar\tau$ equilibrium, in finitely many steps; started from level $L$ they converge to the
$\underline\tau$ equilibrium.
\end{theorem}
\begin{proof}[Proof sketch]
Let $\Phi(\tau)$ be the clock that results when every type plays its lowest best response to $\tau$.
Lemma~\ref{lem:sc} and the monotone clearing equation make $\Phi$ nondecreasing, and
it maps the interval between the all-level-$L$ and the all-base clocks into itself. Tarski's
theorem~\cite{tarski1955lattice} gives its largest fixed point. Any equilibrium clock $\tau$ satisfies
$\tau\le\Phi(\tau)$, so it is at most $\bar\tau$. Levels are lowest at $\bar\tau$ because any equilibrium
profile $\alpha$ at clock $\tau$ satisfies $\alpha\ge\beta^-(\tau)\ge\beta^-(\bar\tau)$, where $\beta^-$ denotes lowest
best responses. Part (b) holds because each type's equilibrium payoff $\max_\ell(1-e^{-w_\ell\tau})(v-k(\ell))$
is increasing in $\tau$. For (c), lowest best responses rise monotonically within a finite set, so the dynamics
settle in finitely many steps at a fixed point of $\Phi$ that is at least, hence equal to, $\bar\tau$.
\end{proof}
In finite games with strategic complementarities, the extremal equilibria bound the long-run behavior of
adaptive learners~\cite{milgrom1990rationalizability,vives1990nash}. For our continuum game this is a conjecture,
which Section~\ref{sec:exp} tests.
Theorem~\ref{thm:lattice} also covers regular registrants under \Rf for any fixed choices of the advanced-degree
registrants: their clock is set by round~1 alone, in which the advanced masses only add a fixed, continuous term
to the clearing function.

\begin{proposition}[Wage rat race]\label{prop:multi}
Let all registrants be identical with levels $\{\ell,\ell'\}$, $\ell<\ell'$, net-value ratio
$\rho=(v-k(\ell'))/(v-k(\ell))$ as in Lemma~\ref{lem:sc}, selection rate $q=C/n$ and $\xi=-\ln(1-q)$. Both ``all at $\ell$'' and ``all at $\ell'$'' are equilibria iff
\[
\frac{1-e^{-\xi w_\ell/w_{\ell'}}}{1-e^{-\xi}}\;\le\;\rho\;\le\;\frac{1-e^{-\xi}}{1-e^{-\xi w_{\ell'}/w_\ell}},
\]
and this interval is nonempty for every $q\in(0,1)$. In both equilibria everybody is selected with
probability $q$, so the high-wage equilibrium is Pareto-dominated for employers.
\end{proposition}
\begin{proof}[Proof sketch]
If everybody is at $\ell$, the clock is $\xi/w_\ell$ and deviating to $\ell'$ is unprofitable iff
$\rho\le R_{\ell\ell'}(\xi/w_\ell)$; if everybody is at $\ell'$, the clock is $\xi/w_{\ell'}$ and deviating is
unprofitable iff $\rho\ge R_{\ell\ell'}(\xi/w_{\ell'})$. The interval is $[R_{\ell\ell'}(\xi/w_{\ell'}),R_{\ell\ell'}(\xi/w_\ell)]$,
nonempty because $R_{\ell\ell'}$ is strictly increasing (Lemma~\ref{lem:sc}).
\end{proof}
Inside the interval there is also a mixed equilibrium at the clock $\tau_0$ with $R_{\ell\ell'}(\tau_0)=\rho$, which
separates the basins of the two pure equilibria. In the limit $w_L/w_1\to\infty$, which approximates the vacated
2021 rule that ranked registrations by wage level~\cite{dhs2021ranking}, the interval for levels $1$ and $L$ tends to
$(0,q]$.
Ticket inflation is neutral for the odds but not for the bill. Figure~\ref{fig:e4}(a) plots the regions. They are
narrow for adjacent levels and wide for levels I vs.\ IV: at the FY2026 rate $q=0.35$ the I-vs-IV interval is
$[0.29,0.43]$, and its width peaks at about $0.41$ near $q\approx0.9$. Heterogeneity restores uniqueness when it is
spread out enough:
\begin{proposition}[Uniqueness under dispersion]\label{prop:unique}
In a single draw with levels $\{1,2\}$, all registrants at base level 1 with a common premium $\Delta$, and a
unit mass of values with density $g$ and cdf $G$ (unlike the finitely many types elsewhere in this section),
the equilibrium is unique if $v\,g(v)\le G(v)$ for all $v\ge2\Delta$ (e.g., if $g$ is nonincreasing on $(0,\infty)$).
\end{proposition}
The condition says that the elasticity of the value cdf $G$ is at most one. It bounds the mass of
registrants who switch down as the clock rises, and hence the loss of hazard, so that the clearing function
is strictly increasing (\appref{app:proofs}). The lognormal of Section~\ref{sec:exp} violates the condition in
its lower tail, so uniqueness there is a numerical finding.

\paragraph{Two rounds break complementarity.}
Under \Rf, the clock of advanced-degree registrants can move \emph{against} their levels. If some advanced-degree
registrants upgrade, more of them win in round 1, crowding out regular registrants. The fixed reserve
$\CA$ is then shared by fewer remaining advanced-degree registrants. For example, with regular mass $0.7$ at
level I, advanced mass $0.3$, $\cR=0.5$ and $\cA=0.05$, moving all advanced registrants from level I to IV raises
$\tauA$ from $\ln3$ to $1.47$. An advanced registrant who stays at level I then sees its probability rise from
$66.7\%$ to $76.9\%$. Among advanced-degree registrants, upgrades are thus partly strategic
\emph{substitutes}. In random populations (\appref{app:exp}), a small upgrade by advanced-degree
registrants raised $\tauA$ in 11.8\% of 18,825 instances under \Rf. Under \Rf, upgrades never raised $\tauR$, and
upgrades by regular registrants never raised either clock, as the proofs of Proposition~\ref{prop:static}
predict. Under \Af, upgrades by advanced-degree registrants raised $\tauR$ in 0.6\% of instances.

\paragraph{Dissipation.} Premia are transfers to workers, but from the employers' side they dissipate rent. We
measure dissipation per winner, as the premium relative to the winner's value, whereas the contest literature
usually measures aggregate expenditure relative to the prize.
\begin{theorem}\label{thm:dissip}
In every equilibrium of every finite or large market, a registrant that raises its level from $b$ to $\ell$
pays a premium of at most $1-w_b/w_\ell$ of its value, which is never more than $1-w_1/w_L$ ($=3/4$ for the H-1B weights). In a single large-market draw with
selection rate $q$ the bound tightens to $1-(1-(1-q)^{w_1/w_L})/q$, which is attained.
\end{theorem}
\begin{proof}[Proof sketch]
Staying at $b$ is feasible and free, so $P(w_\ell)(v-k)\ge P(w_b)v$, i.e., $k/v\le1-P(w_b)/P(w_\ell)$.
Concavity of $P$ in the own weight (Lemma~\ref{lem:clocks}) gives $P(w_b)/P(w_\ell)\ge w_b/w_\ell$. In the large market $P(w)=1-e^{-w\tau}$,
and $\tau\ge \xi/w_L$ with $\xi=-\ln(1-q)$, since the clock is smallest when everybody is at level $L$. The bound
is attained by identical registrants at the lower end of the interval of Proposition~\ref{prop:multi} for $(\ell,\ell')=(1,4)$.
\end{proof}
At the FY2026 selection rate $q=0.35$ the bound is $70.8\%$ (Figure~\ref{fig:e4}b), and it tends to $1$ as
$w_L/w_1\to\infty$, the ranking limit.

\paragraph{Static projections and screening.}
\begin{proposition}\label{prop:static}
(a) In a single draw, and for regular registrants under \Rf, the equilibrium clock is at most the clock
with all registrants at base levels (with $f=0$, so that everybody registers). Hence the RIA-style static
projection weakly overstates the selection
probability of every registrant that does not upgrade, in particular of those whose wage already meets
level IV. (b) In a single draw where all registrants share base level and premia, equilibrium selection probabilities are
nondecreasing in value, so the expected value of selected hires is at least that under the uniform lottery.
\end{proposition}
Part (a) follows because levels can only move up from base. Part (b) follows from Lemma~\ref{lem:sc} and
Chebyshev's sum inequality. Sorting by value requires wage levels to track value, however. When they do not,
weighting can do worse than the uniform lottery:
\begin{proposition}[Welfare guarantee]\label{prop:poa}
In a single large-market draw with selection rate $q$, the expected value of selected hires under every profile
of level choices, in particular in every equilibrium, is at least a fraction $1-(1-q)^{w_1/w_L}$ of the first-best value, and this bound is tight. The uniform lottery
guarantees the larger fraction $q$.
\end{proposition}
\begin{proof}[Proof sketch]
Every registrant is selected with probability at least $1-e^{-w_1\tau}\ge1-(1-q)^{w_1/w_L}$, because
$\tau\ge \xi/w_L$, and the first-best value is at most $\sum_iv_i$. For tightness, take a vanishing mass of high-value
registrants who cannot afford to upgrade among low-value registrants already at level $L$.
\end{proof}
The bound concerns the weighting rule rather than strategic behavior: the tight instance involves no
upgrading. At $q=0.35$ the guarantee is 10.2\%, against 35\% for the uniform lottery.

\section{Computing All Equilibria}\label{sec:algo}

\begin{figure}[t]
\centering
\includegraphics[width=\columnwidth]{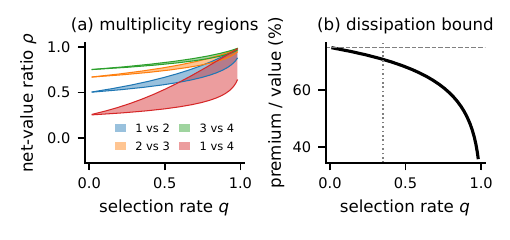}
\caption{(a) Net-value ratios $\rho$ with two coexisting symmetric equilibria (Prop.~\ref{prop:multi}).
(b) Dissipation bound of Theorem~\ref{thm:dissip}; dotted: FY2026.}
\label{fig:e4}
\end{figure}

Complementarity gives the extremal equilibria, and the aggregate clock lets us compute \emph{all} of them.
Fix the types $\Theta$ ($|\Theta|=K$) of one clock, say a single draw. By Lemma~\ref{lem:sc} each type
and each pair of options (the $L$ levels and, optionally, not registering) has at most one indifference clock,
found by bisection. We sort the at most $K\binom{L+1}{2}$ breakpoints. Between consecutive breakpoints the best responses are constant, so the
clearing function $S(\tau)=\sum_\ell M_\ell(1-e^{-w_\ell\tau})$ is continuous and strictly increasing,
where $M_\ell$ is the mass at level $\ell$. At a breakpoint, the types that switch can mix, so $S$ ranges over an interval.
Sweeping the breakpoints in order changes $M$ only for the types indifferent at that breakpoint.
\begin{proposition}\label{prop:algo}
In a single large-market draw with $K$ types and $L$ levels, all equilibrium clocks, together with equilibrium
level masses $M$ at each (not necessarily unique at a tie), can be computed with $O(KL^3\log(KL/\varepsilon))$ operations, up to
precision $\varepsilon$ in the clock.
\end{proposition}
When several types are indifferent at the same breakpoint, the equilibrium profiles at that clock form a
polytope of mixtures that all clear the market. The sweep reports the clock and one such profile. It is a
counterpart of the share-function approach to aggregative contests~\cite{cornes2005asymmetric} for discrete,
type-specific ticket menus, where best responses are step functions of the aggregate.
The single-draw sweep recovers the analytic multiplicity regions exactly (Figure~\ref{fig:e4}a, verified at 28
points). For two rounds we nest the sweep. An outer sweep over the advanced-degree clock fixes the advanced masses.
For each such interval, the regular-type sweep solves the round-1 equation, and the round-2 equation then
determines $\tauA$, which must fall in the interval. At an outer breakpoint we solve for the advanced types'
mixing weight by root finding along each branch of inner solutions. This step is heuristic: it can miss an
equilibrium in which advanced and regular types mix simultaneously on non-generic branches. The nested sweep
takes $O(K_{\sA}K_{\sR}L^4)$ vectorized operations and, with 1,600 types, runs in under a second.

\section{Calibrated Experiments}\label{sec:exp}

\paragraph{Calibration.} We use FY2026 figures: 339,000 eligible beneficiaries and 118,660 selections,
split pro rata $65{:}20$ between rounds. The advanced-degree share is 43.8\% (Section~\ref{sec:rounds}),
base-level distributions by degree come from RIA Table~12, and wages at levels I--IV from RIA Table~15
(\$85.0k, \$103.1k, \$131.5k, \$162.5k). A registrant with current wage $W$ has value $v=H\sigma W$ over an
employment spell of $H$ years. Here $\sigma$, its surplus as a fraction of salary, is lognormal with median
$\bar\sigma$ and log-s.d.\ $0.8$. $H$ cancels, and only $\bar\sigma$ matters. We measure premia in two ways.
\emph{Mean gaps}: the current wage is the level mean $W_b$ and the premium for level $\ell$ is $H(W_\ell-W_b)$
(1,600 types). \emph{Thresholds}: level thresholds lie midway between adjacent level means, the current wage is
uniform within its level's band, and the premium is $H$ times the distance to level $\ell$'s threshold
(8,000 types). Thresholds make upgrading cheaper, especially near the top of a band.

\begin{figure}[t]
\centering
\includegraphics[width=0.68\columnwidth]{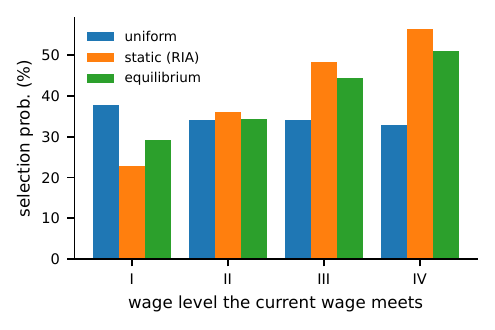}
\caption{Selection probability by base level ($\bar\sigma=0.5$, mean-gap premia).}
\label{fig:p}
\end{figure}

\begin{figure}[t]
\centering
\includegraphics[width=0.7\columnwidth]{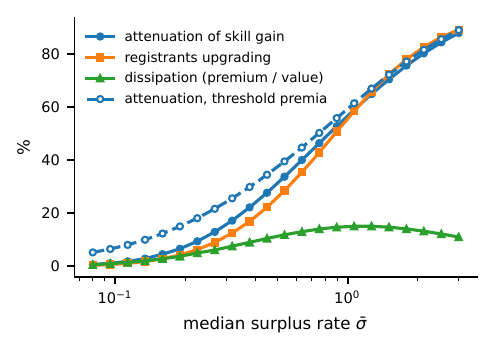}
\caption{Equilibrium outcomes vs.\ median surplus rate (mean-gap premia; dashed: attenuation with threshold
premia). The solver finds a single equilibrium at every point.}
\label{fig:sweep}
\end{figure}

\paragraph{Findings.} In every calibrated scenario our solver finds a single equilibrium, in pure strategies,
after merging near-duplicates whose clocks differ by less than $0.1\%$.
An independent branch-and-prune
search over clock pairs, which covers mixed equilibria and does not use the solver, confirms that no equilibrium with
different outcomes exists in any scenario of Table~\ref{tab:eq} or point of Figure~\ref{fig:sweep} (\appref{app:exp}). Table~\ref{tab:eq} compares the equilibrium with the uniform lottery and with
the static projection. We use the current wage as the proxy for skill. The \emph{skill gain} is the rise in the average
current wage of selected workers over the uniform lottery, and \emph{attenuation} is the share of the static skill
gain lost in equilibrium. Upgrading grows with $\bar\sigma$ and is much larger with threshold premia (27--82\%
of registrants) than with mean gaps (2--56\%). Attenuation tracks it: 4--57\% with mean gaps and 11--59\% with
thresholds, for $\bar\sigma\in[0.15,1]$ (Figure~\ref{fig:sweep}). It comes mainly from level-I registrants, whose
upgrades alone give $29.9\%$ of the $31.4\%$ at $\bar\sigma=0.5$ (mean gaps), and it is positive in all 48
specifications we tried ($3.4$--$78.2\%$, \appref{app:exp}). The \emph{paid} wage of selected workers rises
more than statically projected, and the extra premium serves the rule's aim of higher pay. Workers whose
wage already meets level IV lose: at $\bar\sigma=0.5$ their selection probability falls from 56.3\% to 51.0\%
(mean gaps) or 45.3\% (thresholds) (Figure~\ref{fig:p}). This
holds for both degree groups, and Proposition~\ref{prop:static}(a) predicts it for regular registrants. Dissipation, here aggregate premia over the aggregate value of winners, stays below 16\%, far from the bound of
Theorem~\ref{thm:dissip}. Employer
surplus falls, but the value of selected hires rises 8--17\% over the uniform lottery, versus 5\% statically.
Relative to the first best, the equilibrium attains 56--61\% of the value of selected hires, against 52\% for
the uniform lottery and 55\% statically. Equilibrium sorting by value thus raises allocative efficiency, as in
Proposition~\ref{prop:static}(b), even with heterogeneous base levels and two rounds. The gain persists when
values do not scale with wages: if all values are multiples of the average wage,
static weighting adds nothing, but the equilibrium adds 11--14\% because high-value registrants upgrade
(\appref{app:exp}). The worst case of Proposition~\ref{prop:poa} requires wage levels to be
negatively aligned with value.

\begin{table}[t]
\caption{Calibrated equilibria (FY2026, \Rf). Atten.: share of the static skill gain (\$5,464 with mean gaps,
\$5,577 with thresholds) lost in equilibrium. Paid: rise in the mean paid wage of selected workers over the uniform
lottery. $P_4$: selection probability of registrants whose wage meets level IV, pooled over degrees (static:
56.3\%). Diss.:
premium/value of winners. Value: employers' value of selected hires, gross of premia, relative to the uniform
lottery. FB: the same as a share of the first best, which respects the reserve (uniform: 52.2\%, static:
55.0\%). Static paid gain equals the
static skill gain; static value gain is $+5.3\%$.}
\label{tab:eq}
\small
\setlength{\tabcolsep}{3.2pt}
\begin{tabular}{lrrrrrrr}
\toprule
$\bar\sigma$ & upgr. & atten. & paid & $P_4$ & diss. & value & FB\\
\midrule
\multicolumn{8}{l}{\emph{premia = gaps between level means}}\\
0.15 & 2.4\% & 3.9\% & \$5,831 & 55.8\% & 2.5\% & $+7.9\%$ & 56.3\%\\
0.30 & 11.1\% & 15.6\% & \$7,944 & 54.0\% & 6.9\% & $+12.4\%$ & 58.7\%\\
0.50 & 26.0\% & 31.4\% & \$13,113 & 51.0\% & 11.3\% & $+16.2\%$ & 60.7\%\\
1.00 & 55.7\% & 56.7\% & \$27,328 & 44.4\% & 15.0\% & $+16.7\%$ & 60.9\%\\
\multicolumn{8}{l}{\emph{premia = distance to level thresholds}}\\
0.15 & 26.9\% & 11.4\% & \$6,488 & 51.7\% & 6.5\% & $+10.7\%$ & 57.8\%\\
0.30 & 46.3\% & 24.2\% & \$8,774 & 48.4\% & 9.3\% & $+12.6\%$ & 58.8\%\\
0.50 & 62.9\% & 37.6\% & \$12,601 & 45.3\% & 11.2\% & $+13.3\%$ & 59.2\%\\
1.00 & 82.0\% & 59.4\% & \$21,789 & 40.4\% & 12.1\% & $+11.8\%$ & 58.4\%\\
\bottomrule
\end{tabular}
\end{table}

\paragraph{The advanced-degree share.} In equilibrium the advanced-degree share of selections (55.4\% at
$\bar\sigma=0.5$) is slightly above the static 55.1\% but below the uniform 57.0\%. Advanced-degree
registrants face a higher clock and upgrade less (Lemma~\ref{lem:sc}). Their many level-I members upgrade
from a lower base, however, which partially offsets the coincidental loss of Proposition~\ref{prop:coinc}.

\begin{figure}[t]
\centering
\includegraphics[width=\columnwidth]{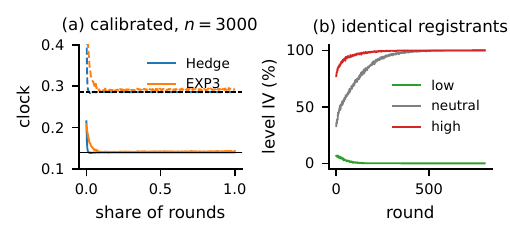}
\caption{(a) Clocks $\tauR$ (solid) and $\tauA$ (dashed) under Hedge and EXP3 (bandit, actual lottery) vs.\ the
computed equilibrium (black). (b) Identical registrants in the multiplicity region.}
\label{fig:learn}
\end{figure}

\paragraph{Learning.} We sample $n=3{,}000$ registrants from the calibrated types ($\bar\sigma=0.5$) and let
them learn. Hedge~\cite{freund1997decision} observes each round the selection rate of each level and degree, which USCIS
could publish and which determines the clocks, and updates on the counterfactual payoff of every level.
EXP3~\cite{auer2002nonstochastic} observes only its own realized payoff from the actual finite two-round
lottery. Both approach the computed equilibrium (Figure~\ref{fig:learn}a). Over the last fifth of the rounds, the
$\ell_1$ distance of the level distribution from equilibrium is $0.003$ for Hedge and $0.04$ for EXP3,
mostly exploration. Other step sizes and a high start behave alike, the smallest step more slowly (\appref{app:exp}).
As the lottery runs yearly, these runs test stability, not adjustment speed.
On 11 finite samples, no registrant gains more than $0.012\%$ of the value of a hire by changing level
(\appref{app:exp}), so the computed profile is an approximate equilibrium of the finite lottery.
With $2{,}000$ identical registrants in the multiplicity region for levels I and IV (Figure~\ref{fig:learn}b,
$\rho$ at the midpoint of the interval), Hedge converges to the low equilibrium from a low start and to the
rat-race equilibrium from a neutral or high start. From a neutral start the outcome depends on $\rho$ (\appref{app:exp}).

\section{Discussion}

Pricing lottery tickets in wages, paid only by winners, makes ticket inflation self-reinforcing. The reserve round interacts with weighting in two directions. Mechanically,
weighting penalizes the lower-paid advanced-degree pool; strategically, the reserve dampens its members'
incentive to upgrade. What static projections miss is that premia raise pay more than the skill of those selected, so screening
on skill is weaker than projected. If the goal is to select
workers who are already highly paid, strategic upgrading works against it. If premia are counted as transfers,
total surplus is the value of selected hires, on which the mechanism sorts better than the uniform lottery,
because employers with more at stake upgrade.

\emph{Limitations.} Our base-level mix comes from petitions rather than registrations, the current wage proxies
skill, and level thresholds are approximated from level means. We treat employers as price-takers in the clock and charge the full premium to the employer. An employer
with 5\% of all registrations that internalizes its effect on the clocks gains at most $0.024\%$ of its payoff and moves
attenuation by at most $0.12$ points (\appref{app:exp}). We do not model
reclassification across occupations~\cite{pwbm2026reclass} or worksite areas, or multiple registrations (2.3\% of eligible ones in FY2026~\cite{uscis2026registration}), whose ``lowest level''
clause creates a weakest-link game. The supplement, code and data are at \suppurl.

\balance
\bibliographystyle{ACM-Reference-Format}
\bibliography{references}


\begin{thebibliography}{57}


\ifx \showCODEN    \undefined \def \showCODEN     #1{\unskip}     \fi
\ifx \showISBNx    \undefined \def \showISBNx     #1{\unskip}     \fi
\ifx \showISBNxiii \undefined \def \showISBNxiii  #1{\unskip}     \fi
\ifx \showISSN     \undefined \def \showISSN      #1{\unskip}     \fi
\ifx \showLCCN     \undefined \def \showLCCN      #1{\unskip}     \fi
\ifx \shownote     \undefined \def \shownote      #1{#1}          \fi
\ifx \showarticletitle \undefined \def \showarticletitle #1{#1}   \fi
\ifx \showURL      \undefined \def \showURL       {\relax}        \fi
\providecommand\bibfield[2]{#2}
\providecommand\bibinfo[2]{#2}
\providecommand\natexlab[1]{#1}
\providecommand\showeprint[2][]{arXiv:#2}

\bibitem[Acemoglu and Jensen(2013)]%
        {acemoglu2013aggregate}
\bibfield{author}{\bibinfo{person}{Daron Acemoglu} {and}
  \bibinfo{person}{Martin~Kaae Jensen}.} \bibinfo{year}{2013}\natexlab{}.
\newblock \showarticletitle{Aggregate Comparative Statics}.
\newblock \bibinfo{journal}{\emph{Games and Economic Behavior}}
  \bibinfo{volume}{81} (\bibinfo{year}{2013}), \bibinfo{pages}{27--49}.
\newblock


\bibitem[Akbarpour et~al\mbox{.}(2024)]%
        {akbarpour2024redistributive}
\bibfield{author}{\bibinfo{person}{Mohammad Akbarpour}, \bibinfo{person}{Piotr
  Dworczak}, {and} \bibinfo{person}{Scott~Duke Kominers}.}
  \bibinfo{year}{2024}\natexlab{}.
\newblock \showarticletitle{Redistributive Allocation Mechanisms}.
\newblock \bibinfo{journal}{\emph{Journal of Political Economy}}
  \bibinfo{volume}{132}, \bibinfo{number}{6} (\bibinfo{year}{2024}),
  \bibinfo{pages}{1831--1875}.
\newblock


\bibitem[Arnosti(2023)]%
        {arnosti2023lottery}
\bibfield{author}{\bibinfo{person}{Nick Arnosti}.}
  \bibinfo{year}{2023}\natexlab{}.
\newblock \showarticletitle{Lottery Design for School Choice}.
\newblock \bibinfo{journal}{\emph{Management Science}} \bibinfo{volume}{69},
  \bibinfo{number}{1} (\bibinfo{year}{2023}), \bibinfo{pages}{244--259}.
\newblock
\href{https://doi.org/10.1287/mnsc.2022.4338}{doi:\nolinkurl{10.1287/mnsc.2022.4338}}


\bibitem[Arnosti and Shi(2020)]%
        {arnosti2020design}
\bibfield{author}{\bibinfo{person}{Nick Arnosti} {and} \bibinfo{person}{Peng
  Shi}.} \bibinfo{year}{2020}\natexlab{}.
\newblock \showarticletitle{Design of Lotteries and Wait-Lists for Affordable
  Housing Allocation}.
\newblock \bibinfo{journal}{\emph{Management Science}} \bibinfo{volume}{66},
  \bibinfo{number}{6} (\bibinfo{year}{2020}), \bibinfo{pages}{2291--2307}.
\newblock
\href{https://doi.org/10.1287/mnsc.2019.3311}{doi:\nolinkurl{10.1287/mnsc.2019.3311}}


\bibitem[Ashlagi et~al\mbox{.}(2019)]%
        {ashlagi2019assigning}
\bibfield{author}{\bibinfo{person}{Itai Ashlagi}, \bibinfo{person}{Afshin
  Nikzad}, {and} \bibinfo{person}{Assaf Romm}.}
  \bibinfo{year}{2019}\natexlab{}.
\newblock \showarticletitle{Assigning More Students to Their Top Choices: A
  Comparison of Tie-Breaking Rules}.
\newblock \bibinfo{journal}{\emph{Games and Economic Behavior}}
  \bibinfo{volume}{115} (\bibinfo{year}{2019}), \bibinfo{pages}{167--187}.
\newblock


\bibitem[Auer et~al\mbox{.}(2002)]%
        {auer2002nonstochastic}
\bibfield{author}{\bibinfo{person}{Peter Auer}, \bibinfo{person}{Nicol{\`o}
  Cesa-Bianchi}, \bibinfo{person}{Yoav Freund}, {and}
  \bibinfo{person}{Robert~E. Schapire}.} \bibinfo{year}{2002}\natexlab{}.
\newblock \showarticletitle{The Nonstochastic Multiarmed Bandit Problem}.
\newblock \bibinfo{journal}{\emph{SIAM J. Comput.}} \bibinfo{volume}{32},
  \bibinfo{number}{1} (\bibinfo{year}{2002}), \bibinfo{pages}{48--77}.
\newblock


\bibitem[Azevedo and Leshno(2016)]%
        {azevedo2016supply}
\bibfield{author}{\bibinfo{person}{Eduardo~M. Azevedo} {and}
  \bibinfo{person}{Jacob~D. Leshno}.} \bibinfo{year}{2016}\natexlab{}.
\newblock \showarticletitle{A Supply and Demand Framework for Two-Sided
  Matching Markets}.
\newblock \bibinfo{journal}{\emph{Journal of Political Economy}}
  \bibinfo{volume}{124}, \bibinfo{number}{5} (\bibinfo{year}{2016}),
  \bibinfo{pages}{1235--1268}.
\newblock


\bibitem[Berry(1993)]%
        {berry1993rent}
\bibfield{author}{\bibinfo{person}{S.~Keith Berry}.}
  \bibinfo{year}{1993}\natexlab{}.
\newblock \showarticletitle{Rent-seeking with multiple winners}.
\newblock \bibinfo{journal}{\emph{Public Choice}} \bibinfo{volume}{77},
  \bibinfo{number}{2} (\bibinfo{year}{1993}), \bibinfo{pages}{437--443}.
\newblock
\href{https://doi.org/10.1007/BF01047881}{doi:\nolinkurl{10.1007/BF01047881}}


\bibitem[Bil{\`o} et~al\mbox{.}(2025)]%
        {bilo2025discrete}
\bibfield{author}{\bibinfo{person}{Vittorio Bil{\`o}}, \bibinfo{person}{Marios
  Mavronicolas}, \bibinfo{person}{Paul~G. Spirakis}, {and}
  \bibinfo{person}{Daniel Windisch}.} \bibinfo{year}{2025}\natexlab{}.
\newblock \showarticletitle{Mixed {N}ash Equilibria in Discrete {T}ullock
  Contests}. In \bibinfo{booktitle}{\emph{Algorithmic Game Theory (SAGT 2025)}}
  \emph{(\bibinfo{series}{Lecture Notes in Computer Science})}.
  \bibinfo{pages}{45--62}.
\newblock
\href{https://doi.org/10.1007/978-3-032-03639-1_3}{doi:\nolinkurl{10.1007/978-3-032-03639-1_3}}


\bibitem[Borjas(2026)]%
        {borjas2026wagegap}
\bibfield{author}{\bibinfo{person}{George~J. Borjas}.}
  \bibinfo{year}{2026}\natexlab{}.
\newblock \bibinfo{booktitle}{\emph{The {H-1B} Wage Gap, Visa Fees, and
  Employer Demand}}.
\newblock \bibinfo{type}{Working Paper} 34793. \bibinfo{institution}{National
  Bureau of Economic Research}.
\newblock


\bibitem[Carmona and Podczeck(2009)]%
        {carmona2009existence}
\bibfield{author}{\bibinfo{person}{Guilherme Carmona} {and}
  \bibinfo{person}{Konrad Podczeck}.} \bibinfo{year}{2009}\natexlab{}.
\newblock \showarticletitle{On the Existence of Pure-Strategy Equilibria in
  Large Games}.
\newblock \bibinfo{journal}{\emph{Journal of Economic Theory}}
  \bibinfo{volume}{144}, \bibinfo{number}{3} (\bibinfo{year}{2009}),
  \bibinfo{pages}{1300--1319}.
\newblock


\bibitem[Clark and Riis(1996)]%
        {clark1996multi}
\bibfield{author}{\bibinfo{person}{Derek~J. Clark} {and}
  \bibinfo{person}{Christian Riis}.} \bibinfo{year}{1996}\natexlab{}.
\newblock \showarticletitle{A multi-winner nested rent-seeking contest}.
\newblock \bibinfo{journal}{\emph{Public Choice}} \bibinfo{volume}{87},
  \bibinfo{number}{1-2} (\bibinfo{year}{1996}), \bibinfo{pages}{177--184}.
\newblock
\href{https://doi.org/10.1007/BF00151735}{doi:\nolinkurl{10.1007/BF00151735}}


\bibitem[Condorelli(2013)]%
        {condorelli2013market}
\bibfield{author}{\bibinfo{person}{Daniele Condorelli}.}
  \bibinfo{year}{2013}\natexlab{}.
\newblock \showarticletitle{Market and Non-Market Mechanisms for the Optimal
  Allocation of Scarce Resources}.
\newblock \bibinfo{journal}{\emph{Games and Economic Behavior}}
  \bibinfo{volume}{82} (\bibinfo{year}{2013}), \bibinfo{pages}{582--591}.
\newblock


\bibitem[Cornes and Hartley(2005)]%
        {cornes2005asymmetric}
\bibfield{author}{\bibinfo{person}{Richard Cornes} {and} \bibinfo{person}{Roger
  Hartley}.} \bibinfo{year}{2005}\natexlab{}.
\newblock \showarticletitle{Asymmetric contests with general technologies}.
\newblock \bibinfo{journal}{\emph{Economic Theory}} \bibinfo{volume}{26},
  \bibinfo{number}{4} (\bibinfo{year}{2005}), \bibinfo{pages}{923--946}.
\newblock
\href{https://doi.org/10.1007/s00199-004-0566-5}{doi:\nolinkurl{10.1007/s00199-004-0566-5}}


\bibitem[Dixit(1987)]%
        {dixit1987strategic}
\bibfield{author}{\bibinfo{person}{Avinash Dixit}.}
  \bibinfo{year}{1987}\natexlab{}.
\newblock \showarticletitle{Strategic Behavior in Contests}.
\newblock \bibinfo{journal}{\emph{American Economic Review}}
  \bibinfo{volume}{77}, \bibinfo{number}{5} (\bibinfo{year}{1987}),
  \bibinfo{pages}{891--898}.
\newblock


\bibitem[Doran et~al\mbox{.}(2022)]%
        {doran2022effects}
\bibfield{author}{\bibinfo{person}{Kirk Doran}, \bibinfo{person}{Alexander
  Gelber}, {and} \bibinfo{person}{Adam Isen}.} \bibinfo{year}{2022}\natexlab{}.
\newblock \showarticletitle{The Effects of High-Skilled Immigration Policy on
  Firms: Evidence from Visa Lotteries}.
\newblock \bibinfo{journal}{\emph{Journal of Political Economy}}
  \bibinfo{volume}{130}, \bibinfo{number}{10} (\bibinfo{year}{2022}),
  \bibinfo{pages}{2501--2533}.
\newblock


\bibitem[Dur et~al\mbox{.}(2018)]%
        {dur2018reserve}
\bibfield{author}{\bibinfo{person}{Umut Dur}, \bibinfo{person}{Scott~Duke
  Kominers}, \bibinfo{person}{Parag~A. Pathak}, {and} \bibinfo{person}{Tayfun
  S{\"o}nmez}.} \bibinfo{year}{2018}\natexlab{}.
\newblock \showarticletitle{Reserve Design: Unintended Consequences and the
  Demise of {B}oston's Walk Zones}.
\newblock \bibinfo{journal}{\emph{Journal of Political Economy}}
  \bibinfo{volume}{126}, \bibinfo{number}{6} (\bibinfo{year}{2018}),
  \bibinfo{pages}{2457--2479}.
\newblock


\bibitem[Efraimidis and Spirakis(2006)]%
        {efraimidis2006weighted}
\bibfield{author}{\bibinfo{person}{Pavlos~S. Efraimidis} {and}
  \bibinfo{person}{Paul~G. Spirakis}.} \bibinfo{year}{2006}\natexlab{}.
\newblock \showarticletitle{Weighted Random Sampling with a Reservoir}.
\newblock \bibinfo{journal}{\emph{Inform. Process. Lett.}}
  \bibinfo{volume}{97}, \bibinfo{number}{5} (\bibinfo{year}{2006}),
  \bibinfo{pages}{181--185}.
\newblock


\bibitem[Fog(2008)]%
        {fog2008calculation}
\bibfield{author}{\bibinfo{person}{Agner Fog}.}
  \bibinfo{year}{2008}\natexlab{}.
\newblock \showarticletitle{Calculation Methods for {W}allenius' Noncentral
  Hypergeometric Distribution}.
\newblock \bibinfo{journal}{\emph{Communications in Statistics -- Simulation
  and Computation}} \bibinfo{volume}{37}, \bibinfo{number}{2}
  (\bibinfo{year}{2008}), \bibinfo{pages}{258--273}.
\newblock


\bibitem[Freund and Schapire(1997)]%
        {freund1997decision}
\bibfield{author}{\bibinfo{person}{Yoav Freund} {and}
  \bibinfo{person}{Robert~E. Schapire}.} \bibinfo{year}{1997}\natexlab{}.
\newblock \showarticletitle{A Decision-Theoretic Generalization of On-Line
  Learning and an Application to Boosting}.
\newblock \bibinfo{journal}{\emph{J. Comput. System Sci.}}
  \bibinfo{volume}{55}, \bibinfo{number}{1} (\bibinfo{year}{1997}),
  \bibinfo{pages}{119--139}.
\newblock


\bibitem[Fu and Lu(2009)]%
        {fu2009beauty}
\bibfield{author}{\bibinfo{person}{Qiang Fu} {and} \bibinfo{person}{Jingfeng
  Lu}.} \bibinfo{year}{2009}\natexlab{}.
\newblock \showarticletitle{The beauty of ``bigness'': On optimal design of
  multi-winner contests}.
\newblock \bibinfo{journal}{\emph{Games and Economic Behavior}}
  \bibinfo{volume}{66}, \bibinfo{number}{1} (\bibinfo{year}{2009}),
  \bibinfo{pages}{146--161}.
\newblock
\href{https://doi.org/10.1016/j.geb.2008.05.006}{doi:\nolinkurl{10.1016/j.geb.2008.05.006}}


\bibitem[Fu and Lu(2012)]%
        {fu2012micro}
\bibfield{author}{\bibinfo{person}{Qiang Fu} {and} \bibinfo{person}{Jingfeng
  Lu}.} \bibinfo{year}{2012}\natexlab{}.
\newblock \showarticletitle{Micro foundations of multi-prize lottery contests:
  a perspective of noisy performance ranking}.
\newblock \bibinfo{journal}{\emph{Social Choice and Welfare}}
  \bibinfo{volume}{38}, \bibinfo{number}{3} (\bibinfo{year}{2012}),
  \bibinfo{pages}{497--517}.
\newblock
\href{https://doi.org/10.1007/s00355-011-0542-5}{doi:\nolinkurl{10.1007/s00355-011-0542-5}}


\bibitem[Fu et~al\mbox{.}(2014)]%
        {fu2014reverse}
\bibfield{author}{\bibinfo{person}{Qiang Fu}, \bibinfo{person}{Jingfeng Lu},
  {and} \bibinfo{person}{Zhewei Wang}.} \bibinfo{year}{2014}\natexlab{}.
\newblock \showarticletitle{``Reverse'' nested lottery contests}.
\newblock \bibinfo{journal}{\emph{Journal of Mathematical Economics}}
  \bibinfo{volume}{50} (\bibinfo{year}{2014}), \bibinfo{pages}{128--140}.
\newblock
\href{https://doi.org/10.1016/j.jmateco.2013.08.007}{doi:\nolinkurl{10.1016/j.jmateco.2013.08.007}}


\bibitem[Fu et~al\mbox{.}(2022)]%
        {fu2022existence}
\bibfield{author}{\bibinfo{person}{Qiang Fu}, \bibinfo{person}{Zenan Wu}, {and}
  \bibinfo{person}{Yuxuan Zhu}.} \bibinfo{year}{2022}\natexlab{}.
\newblock \showarticletitle{On equilibrium existence in generalized multi-prize
  nested lottery contests}.
\newblock \bibinfo{journal}{\emph{Journal of Economic Theory}}
  \bibinfo{volume}{200} (\bibinfo{year}{2022}), \bibinfo{pages}{105377}.
\newblock
\href{https://doi.org/10.1016/j.jet.2021.105377}{doi:\nolinkurl{10.1016/j.jet.2021.105377}}


\bibitem[Fu et~al\mbox{.}(2023)]%
        {fu2023uniqueness}
\bibfield{author}{\bibinfo{person}{Qiang Fu}, \bibinfo{person}{Zenan Wu}, {and}
  \bibinfo{person}{Yuxuan Zhu}.} \bibinfo{year}{2023}\natexlab{}.
\newblock \showarticletitle{On equilibrium uniqueness in generalized
  multi-prize nested lottery contests}.
\newblock \bibinfo{journal}{\emph{Games and Economic Behavior}}
  \bibinfo{volume}{139} (\bibinfo{year}{2023}), \bibinfo{pages}{180--199}.
\newblock
\href{https://doi.org/10.1016/j.geb.2023.02.006}{doi:\nolinkurl{10.1016/j.geb.2023.02.006}}


\bibitem[Ghosh and Goldberg(2023)]%
        {ghosh2023brd}
\bibfield{author}{\bibinfo{person}{Abheek Ghosh} {and} \bibinfo{person}{Paul~W.
  Goldberg}.} \bibinfo{year}{2023}\natexlab{}.
\newblock \showarticletitle{Best-Response Dynamics in Lottery Contests}. In
  \bibinfo{booktitle}{\emph{Proceedings of the 24th ACM Conference on Economics
  and Computation (EC '23)}}. \bibinfo{pages}{736}.
\newblock
\href{https://doi.org/10.1145/3580507.3597777}{doi:\nolinkurl{10.1145/3580507.3597777}}


\bibitem[H{\'a}jek(1981)]%
        {hajek1981sampling}
\bibfield{author}{\bibinfo{person}{Jaroslav H{\'a}jek}.}
  \bibinfo{year}{1981}\natexlab{}.
\newblock \bibinfo{booktitle}{\emph{Sampling from a Finite Population}}.
\newblock \bibinfo{publisher}{Marcel Dekker}, \bibinfo{address}{New York}.
\newblock


\bibitem[Hartline and Roughgarden(2008)]%
        {hartline2008optimal}
\bibfield{author}{\bibinfo{person}{Jason~D. Hartline} {and}
  \bibinfo{person}{Tim Roughgarden}.} \bibinfo{year}{2008}\natexlab{}.
\newblock \showarticletitle{Optimal Mechanism Design and Money Burning}. In
  \bibinfo{booktitle}{\emph{Proceedings of the 40th Annual ACM Symposium on
  Theory of Computing (STOC)}}. \bibinfo{pages}{75--84}.
\newblock


\bibitem[He et~al\mbox{.}(2026)]%
        {he2024complexity}
\bibfield{author}{\bibinfo{person}{Yu He}, \bibinfo{person}{Fan Yao},
  \bibinfo{person}{Yang Yu}, \bibinfo{person}{Xiaoyun Qiu},
  \bibinfo{person}{Minming Li}, {and} \bibinfo{person}{Haifeng Xu}.}
  \bibinfo{year}{2026}\natexlab{}.
\newblock \bibinfo{title}{The Complexity of {T}ullock Contests}.
\newblock
\shownote{In Proc.\ 27th ACM Conference on Economics and Computation (EC 2026);
  arXiv:2412.06444}.
\newblock
\showeprint[arxiv]{2412.06444}~[cs.GT]


\bibitem[Kalai(2004)]%
        {kalai2004large}
\bibfield{author}{\bibinfo{person}{Ehud Kalai}.}
  \bibinfo{year}{2004}\natexlab{}.
\newblock \showarticletitle{Large Robust Games}.
\newblock \bibinfo{journal}{\emph{Econometrica}} \bibinfo{volume}{72},
  \bibinfo{number}{6} (\bibinfo{year}{2004}), \bibinfo{pages}{1631--1665}.
\newblock


\bibitem[Kaplan et~al\mbox{.}(2003)]%
        {kaplan2003innovative}
\bibfield{author}{\bibinfo{person}{Todd~R. Kaplan}, \bibinfo{person}{Israel
  Luski}, {and} \bibinfo{person}{David Wettstein}.}
  \bibinfo{year}{2003}\natexlab{}.
\newblock \showarticletitle{Innovative Activity and Sunk Cost}.
\newblock \bibinfo{journal}{\emph{International Journal of Industrial
  Organization}} \bibinfo{volume}{21}, \bibinfo{number}{8}
  (\bibinfo{year}{2003}), \bibinfo{pages}{1111--1133}.
\newblock


\bibitem[Mas-Colell(1984)]%
        {mascolell1984theorem}
\bibfield{author}{\bibinfo{person}{Andreu Mas-Colell}.}
  \bibinfo{year}{1984}\natexlab{}.
\newblock \showarticletitle{On a Theorem of {S}chmeidler}.
\newblock \bibinfo{journal}{\emph{Journal of Mathematical Economics}}
  \bibinfo{volume}{13}, \bibinfo{number}{3} (\bibinfo{year}{1984}),
  \bibinfo{pages}{201--206}.
\newblock


\bibitem[Matros and Armanios(2009)]%
        {matros2009tullock}
\bibfield{author}{\bibinfo{person}{Alexander Matros} {and}
  \bibinfo{person}{Daniel Armanios}.} \bibinfo{year}{2009}\natexlab{}.
\newblock \showarticletitle{Tullock's Contest with Reimbursements}.
\newblock \bibinfo{journal}{\emph{Public Choice}} \bibinfo{volume}{141},
  \bibinfo{number}{1-2} (\bibinfo{year}{2009}), \bibinfo{pages}{49--63}.
\newblock


\bibitem[Milgrom and Roberts(1990)]%
        {milgrom1990rationalizability}
\bibfield{author}{\bibinfo{person}{Paul Milgrom} {and} \bibinfo{person}{John
  Roberts}.} \bibinfo{year}{1990}\natexlab{}.
\newblock \showarticletitle{Rationalizability, Learning, and Equilibrium in
  Games with Strategic Complementarities}.
\newblock \bibinfo{journal}{\emph{Econometrica}} \bibinfo{volume}{58},
  \bibinfo{number}{6} (\bibinfo{year}{1990}), \bibinfo{pages}{1255--1277}.
\newblock


\bibitem[Milgrom and Shannon(1994)]%
        {milgrom1994monotone}
\bibfield{author}{\bibinfo{person}{Paul Milgrom} {and} \bibinfo{person}{Chris
  Shannon}.} \bibinfo{year}{1994}\natexlab{}.
\newblock \showarticletitle{Monotone Comparative Statics}.
\newblock \bibinfo{journal}{\emph{Econometrica}} \bibinfo{volume}{62},
  \bibinfo{number}{1} (\bibinfo{year}{1994}), \bibinfo{pages}{157--180}.
\newblock


\bibitem[Morgan(2000)]%
        {morgan2000financing}
\bibfield{author}{\bibinfo{person}{John Morgan}.}
  \bibinfo{year}{2000}\natexlab{}.
\newblock \showarticletitle{Financing Public Goods by Means of Lotteries}.
\newblock \bibinfo{journal}{\emph{Review of Economic Studies}}
  \bibinfo{volume}{67}, \bibinfo{number}{4} (\bibinfo{year}{2000}),
  \bibinfo{pages}{761--784}.
\newblock


\bibitem[Olszewski and Siegel(2016)]%
        {olszewski2016large}
\bibfield{author}{\bibinfo{person}{Wojciech Olszewski} {and}
  \bibinfo{person}{Ron Siegel}.} \bibinfo{year}{2016}\natexlab{}.
\newblock \showarticletitle{Large Contests}.
\newblock \bibinfo{journal}{\emph{Econometrica}} \bibinfo{volume}{84},
  \bibinfo{number}{2} (\bibinfo{year}{2016}), \bibinfo{pages}{835--854}.
\newblock
\href{https://doi.org/10.3982/ECTA11696}{doi:\nolinkurl{10.3982/ECTA11696}}


\bibitem[Pathak et~al\mbox{.}(2025)]%
        {pathak2025immigration}
\bibfield{author}{\bibinfo{person}{Parag~A. Pathak}, \bibinfo{person}{Alex
  Rees-Jones}, {and} \bibinfo{person}{Tayfun S{\"o}nmez}.}
  \bibinfo{year}{2025}\natexlab{}.
\newblock \showarticletitle{Immigration Lottery Design: Engineered and
  Coincidental Consequences of {H-1B} Reforms}.
\newblock \bibinfo{journal}{\emph{Review of Economics and Statistics}}
  \bibinfo{volume}{107}, \bibinfo{number}{1} (\bibinfo{year}{2025}),
  \bibinfo{pages}{1--13}.
\newblock
\href{https://doi.org/10.1162/rest_a_01252}{doi:\nolinkurl{10.1162/rest_a_01252}}


\bibitem[{Penn Wharton Budget Model}(2026a)]%
        {pwbm2026reclass}
\bibfield{author}{\bibinfo{person}{{Penn Wharton Budget Model}}.}
  \bibinfo{year}{2026}\natexlab{a}.
\newblock \bibinfo{title}{How Strategic Reclassification Can Undercut the New
  {H-1B} Lottery Design}.
\newblock
  \bibinfo{howpublished}{\url{https://budgetmodel.wharton.upenn.edu/p/2026-03-04-how-strategic-reclassification-can-undercut-the-new-h-1b-lottery-design/}}.
\newblock


\bibitem[{Penn Wharton Budget Model}(2026b)]%
        {pwbm2026projected}
\bibfield{author}{\bibinfo{person}{{Penn Wharton Budget Model}}.}
  \bibinfo{year}{2026}\natexlab{b}.
\newblock \bibinfo{title}{Projected Effects of the New (March 2026) {H-1B} Visa
  Lottery}.
\newblock
  \bibinfo{howpublished}{\url{https://budgetmodel.wharton.upenn.edu/p/2026-02-02-projected-effects-of-the-new-march-2026-h-1b-visa-lottery/}}.
\newblock


\bibitem[Plackett(1975)]%
        {plackett1975analysis}
\bibfield{author}{\bibinfo{person}{R.~L. Plackett}.}
  \bibinfo{year}{1975}\natexlab{}.
\newblock \showarticletitle{The Analysis of Permutations}.
\newblock \bibinfo{journal}{\emph{Applied Statistics}} \bibinfo{volume}{24},
  \bibinfo{number}{2} (\bibinfo{year}{1975}), \bibinfo{pages}{193--202}.
\newblock
\href{https://doi.org/10.2307/2346567}{doi:\nolinkurl{10.2307/2346567}}


\bibitem[Ros{\'e}n(1972)]%
        {rosen1972asymptotic}
\bibfield{author}{\bibinfo{person}{Bengt Ros{\'e}n}.}
  \bibinfo{year}{1972}\natexlab{}.
\newblock \showarticletitle{Asymptotic Theory for Successive Sampling with
  Varying Probabilities Without Replacement, {I}}.
\newblock \bibinfo{journal}{\emph{The Annals of Mathematical Statistics}}
  \bibinfo{volume}{43}, \bibinfo{number}{2} (\bibinfo{year}{1972}),
  \bibinfo{pages}{373--397}.
\newblock


\bibitem[Ros{\'e}n(1997)]%
        {rosen1997sampling}
\bibfield{author}{\bibinfo{person}{Bengt Ros{\'e}n}.}
  \bibinfo{year}{1997}\natexlab{}.
\newblock \showarticletitle{On Sampling with Probability Proportional to Size}.
\newblock \bibinfo{journal}{\emph{Journal of Statistical Planning and
  Inference}} \bibinfo{volume}{62}, \bibinfo{number}{2} (\bibinfo{year}{1997}),
  \bibinfo{pages}{159--191}.
\newblock


\bibitem[Schmeidler(1973)]%
        {schmeidler1973equilibrium}
\bibfield{author}{\bibinfo{person}{David Schmeidler}.}
  \bibinfo{year}{1973}\natexlab{}.
\newblock \showarticletitle{Equilibrium Points of Nonatomic Games}.
\newblock \bibinfo{journal}{\emph{Journal of Statistical Physics}}
  \bibinfo{volume}{7}, \bibinfo{number}{4} (\bibinfo{year}{1973}),
  \bibinfo{pages}{295--300}.
\newblock


\bibitem[Siegel(2009)]%
        {siegel2009allpay}
\bibfield{author}{\bibinfo{person}{Ron Siegel}.}
  \bibinfo{year}{2009}\natexlab{}.
\newblock \showarticletitle{All-Pay Contests}.
\newblock \bibinfo{journal}{\emph{Econometrica}} \bibinfo{volume}{77},
  \bibinfo{number}{1} (\bibinfo{year}{2009}), \bibinfo{pages}{71--92}.
\newblock


\bibitem[Sparber(2026)]%
        {sparber2026weighting}
\bibfield{author}{\bibinfo{person}{Chad Sparber}.}
  \bibinfo{year}{2026}\natexlab{}.
\newblock \showarticletitle{Weighting the {H-1B} lottery: implications for
  worker diversity and employment concentration in {H-1B}-dependent firms}.
\newblock \bibinfo{journal}{\emph{Applied Economics Letters}}
  (\bibinfo{year}{2026}), \bibinfo{pages}{1--6}.
\newblock
\href{https://doi.org/10.1080/13504851.2026.2651982}{doi:\nolinkurl{10.1080/13504851.2026.2651982}}


\bibitem[Szidarovszky and Okuguchi(1997)]%
        {szidarovszky1997existence}
\bibfield{author}{\bibinfo{person}{Ferenc Szidarovszky} {and}
  \bibinfo{person}{Koji Okuguchi}.} \bibinfo{year}{1997}\natexlab{}.
\newblock \showarticletitle{On the Existence and Uniqueness of Pure {N}ash
  Equilibrium in Rent-Seeking Games}.
\newblock \bibinfo{journal}{\emph{Games and Economic Behavior}}
  \bibinfo{volume}{18}, \bibinfo{number}{1} (\bibinfo{year}{1997}),
  \bibinfo{pages}{135--140}.
\newblock
\href{https://doi.org/10.1006/game.1997.0517}{doi:\nolinkurl{10.1006/game.1997.0517}}


\bibitem[Tarski(1955)]%
        {tarski1955lattice}
\bibfield{author}{\bibinfo{person}{Alfred Tarski}.}
  \bibinfo{year}{1955}\natexlab{}.
\newblock \showarticletitle{A Lattice-Theoretical Fixpoint Theorem and its
  Applications}.
\newblock \bibinfo{journal}{\emph{Pacific J. Math.}} \bibinfo{volume}{5},
  \bibinfo{number}{2} (\bibinfo{year}{1955}), \bibinfo{pages}{285--309}.
\newblock


\bibitem[Topkis(1978)]%
        {topkis1978minimizing}
\bibfield{author}{\bibinfo{person}{Donald~M. Topkis}.}
  \bibinfo{year}{1978}\natexlab{}.
\newblock \showarticletitle{Minimizing a Submodular Function on a Lattice}.
\newblock \bibinfo{journal}{\emph{Operations Research}} \bibinfo{volume}{26},
  \bibinfo{number}{2} (\bibinfo{year}{1978}), \bibinfo{pages}{305--321}.
\newblock


\bibitem[Tullock(1980)]%
        {tullock1980efficient}
\bibfield{author}{\bibinfo{person}{Gordon Tullock}.}
  \bibinfo{year}{1980}\natexlab{}.
\newblock \showarticletitle{Efficient Rent Seeking}.
\newblock In \bibinfo{booktitle}{\emph{Toward a Theory of the Rent-Seeking
  Society}}, \bibfield{editor}{\bibinfo{person}{James~M. Buchanan},
  \bibinfo{person}{Robert~D. Tollison}, {and} \bibinfo{person}{Gordon Tullock}}
  (Eds.). \bibinfo{publisher}{Texas A\&M University Press},
  \bibinfo{pages}{97--112}.
\newblock


\bibitem[{U.S. Citizenship and Immigration Services}(2026)]%
        {uscis2026registration}
\bibfield{author}{\bibinfo{person}{{U.S. Citizenship and Immigration
  Services}}.} \bibinfo{year}{2026}\natexlab{}.
\newblock \bibinfo{title}{{H-1B} Electronic Registration Process}.
\newblock
  \bibinfo{howpublished}{\url{https://www.uscis.gov/working-in-the-united-states/temporary-workers/h-1b-specialty-occupations/h-1b-electronic-registration-process}}.
\newblock
\shownote{Accessed September 2026}.
\newblock


\bibitem[{U.S. Department of Homeland Security}(2021)]%
        {dhs2021ranking}
\bibfield{author}{\bibinfo{person}{{U.S. Department of Homeland Security}}.}
  \bibinfo{year}{2021}\natexlab{}.
\newblock \bibinfo{title}{Modification of Registration Requirement for
  Petitioners Seeking To File Cap-Subject {H-1B} Petitions (Final Rule)}.
\newblock \bibinfo{howpublished}{86 Fed. Reg. 1676}.
\newblock
\shownote{Wage-level ranking rule; subsequently vacated and withdrawn}.
\newblock


\bibitem[{U.S. Department of Homeland Security}(2025)]%
        {dhs2025weighted}
\bibfield{author}{\bibinfo{person}{{U.S. Department of Homeland Security}}.}
  \bibinfo{year}{2025}\natexlab{}.
\newblock \bibinfo{title}{Weighted Selection Process for Registrants and
  Petitioners Seeking To File Cap-Subject {H-1B} Petitions (Final Rule)}.
\newblock \bibinfo{howpublished}{90 Fed. Reg. 60864, FR Doc. 2025-23853}.
\newblock
\shownote{RIN 1615-AD01; effective Feb.\ 27, 2026}.
\newblock


\bibitem[{U.S. Department of Homeland Security}(2026)]%
        {dhs2026fee}
\bibfield{author}{\bibinfo{person}{{U.S. Department of Homeland Security}}.}
  \bibinfo{year}{2026}\natexlab{}.
\newblock \bibinfo{title}{Fee for Certain {H-1B} Petitions (Notice of Proposed
  Rulemaking)}.
\newblock \bibinfo{howpublished}{91 Fed. Reg. 54817, FR Doc. 2026-17324}.
\newblock


\bibitem[Vives(1990)]%
        {vives1990nash}
\bibfield{author}{\bibinfo{person}{Xavier Vives}.}
  \bibinfo{year}{1990}\natexlab{}.
\newblock \showarticletitle{Nash Equilibrium with Strategic Complementarities}.
\newblock \bibinfo{journal}{\emph{Journal of Mathematical Economics}}
  \bibinfo{volume}{19}, \bibinfo{number}{3} (\bibinfo{year}{1990}),
  \bibinfo{pages}{305--321}.
\newblock


\bibitem[Yamazaki(2008)]%
        {yamazaki2008existence}
\bibfield{author}{\bibinfo{person}{Takeshi Yamazaki}.}
  \bibinfo{year}{2008}\natexlab{}.
\newblock \showarticletitle{On the Existence and Uniqueness of Pure-Strategy
  {N}ash Equilibrium in Asymmetric Rent-Seeking Contests}.
\newblock \bibinfo{journal}{\emph{Journal of Public Economic Theory}}
  \bibinfo{volume}{10}, \bibinfo{number}{2} (\bibinfo{year}{2008}),
  \bibinfo{pages}{317--327}.
\newblock
\href{https://doi.org/10.1111/j.1467-9779.2008.00364.x}{doi:\nolinkurl{10.1111/j.1467-9779.2008.00364.x}}


\bibitem[Yates(2011)]%
        {yates2011winner}
\bibfield{author}{\bibinfo{person}{Andrew~J. Yates}.}
  \bibinfo{year}{2011}\natexlab{}.
\newblock \showarticletitle{Winner-Pay Contests}.
\newblock \bibinfo{journal}{\emph{Public Choice}} \bibinfo{volume}{147},
  \bibinfo{number}{1-2} (\bibinfo{year}{2011}), \bibinfo{pages}{93--106}.
\newblock


\end{thebibliography}

\iffull
\clearpage
\appendix
\section{Proofs}\label{app:proofs}

Throughout, $w_1<w_2<\dots<w_L$ and a registrant's clock is $X_i=E_i/w_{\ell_i}$ with $E_i$ i.i.d.\ $\mathrm{Exp}(1)$.
In the large market, $\mu_\theta$ is the mass of type $\theta$, $m=\sum_\theta\mu_\theta$ the total mass, and, for a single
draw, $c$ the selected mass, so $q=c/m$.

\subsection{Lemma~\ref{lem:clocks} and the threshold representation}
\emph{(a)} Among clocks $\{X_j\}_{j\in S}$, the minimum is $X_j$ with probability $w_j/\sum_{h\in S}w_h$, the
probability that the first draw of a weighted draw selects $j$. Conditional on $\min_S X=X_j=t$, the residual clocks
$X_h-t$, $h\in S\setminus\{j\}$, are independent $\mathrm{Exp}(w_h)$ by memorylessness. Hence the second-smallest
clock has the law of the second draw from $S\setminus\{j\}$, and so on by induction.
\emph{(b)} By (a), round 1 selects the $\CR$ smallest clocks. Condition on the round-1 outcome and its largest
selected clock $\tau_1$. The residual clocks $X_h-\tau_1$ of the unselected registrants are independent
$\mathrm{Exp}(w_h)$ and independent of the round-1 outcome, so by (a) round 2 selects the $\CA$ smallest residual
clocks among remaining $\sA$ registrants. These are the $\CA$ smallest original clocks, since all were shifted by
the same $\tau_1$. \emph{(c)} As in (b), except that regular registrants did not take part in round 1: their clocks
are unshifted, while the remaining advanced ones are shifted by $\tau_1$.

\emph{Threshold representation.} Fix registrant $i$ and everybody else's levels. In each case of the lemma there
is a random variable $T_i$, a function of $(X_j)_{j\ne i}$ only, such that $i$ is selected iff $X_i<T_i$:
\begin{itemize}
\item single round, or $i\in\sR$ under \Rf: $T_i$ is the $C$-th ($\CR$-th) smallest clock among the others;
\item $i\in\sA$ under \Rf: with $s$ the $\CR$-th smallest clock among the others, $T_i$ is the $\CA$-th smallest
advanced clock among the others that exceeds $s$ ($T_i=\infty$ if there are fewer);
\item under \Af, $T_i$ is defined analogously from the $\CA$-th smallest advanced clock among the others and the
residual clocks.
\end{itemize}
Since $X_i$ is independent of $T_i$, we have $P_i(w)=\E[1-e^{-wT_i}]$, where $w$ is $i$'s weight. This function is
increasing and concave in $w$ and vanishes at $0$. Hence $P_i(w)/w$ is nonincreasing, the property used in
Theorem~\ref{thm:dissip}.

\subsection{Theorem~\ref{thm:exact}}
\emph{Single round.} Conditioning on $X_i=t$, which has density $w_ie^{-w_it}$, we get
$P_i=\int_0^\infty w_ie^{-w_it}\Pr[\#\{j\ne i:X_j<t\}\le C-1]\,dt$. The indicators $\mathbf 1[X_j<t]$ are
independent Bernoulli$(1-e^{-w_jt})$. Substituting $x=e^{-t}$ gives~\eqref{eq:integral}. Let
$Q_k(x)=\Pr[\#\{j\ne i:X_j<t\}=k]$ for $k<C$. Processing the others one at a time,
$Q_k\leftarrow Q_k\,x^{w_j}+Q_{k-1}(1-x^{w_j})$ keeps $Q_k$ a polynomial with integer coefficients and
degree at most $w_{\max}n$. The DP uses $O(nC)$ polynomial updates of cost $O(w_{\max}n)$ each, on integers of
$O(n\log(w_{\max}n))$ bits. Finally $\int_0^1w_ix^{w_i-1}x^a\,dx=w_i/(w_i+a)$.

\emph{Two rounds, \Rf.} Regular registrants are covered by the single-round formula with $C=\CR$. For
$i\in\sA$, $P_i=P^{(1)}_i+P^{(2)}_i$, where $P^{(1)}_i$ is the single-round term. Let $j$ be the other
registrant whose clock $X_j=s$ is the $\CR$-th smallest among the others. Then $i$ loses round 1 and wins round
2 iff $X_i=t>s$ and fewer than $\CA$ advanced others have clocks in $(s,t)$. Hence
\[
P^{(2)}_i=\iint_{0<s<t}w_ie^{-w_it}\sum_{j\ne i}w_je^{-w_js}\,\pi_{ij}(s,t)\,ds\,dt,
\]
where $\pi_{ij}(s,t)=\Pr[N^{<s}_{-ij}=\CR-1,\ N^{\sA,(s,t)}_{-ij}\le\CA-1]$ and the counts refer to
registrants other than $i,j$. Put $y=e^{-s}$ and $u=e^{-t}$. Each such registrant
$h$ falls below $s$ with probability $1-y^{w_h}$, in $(s,t)$ with probability $y^{w_h}-u^{w_h}$, and above $t$
with probability $u^{w_h}$. A DP over $h$ that tracks the two truncated counts yields bivariate
integer polynomials, and $\iint_{0<u<y<1}y^au^b\,du\,dy=1/((b+1)(a+b+2))$. The sum over $j$ is handled by
grouping registrants by (weight, degree), or by $n$ repetitions of the DP. The total time is polynomial in
$n$ and $w_{\max}$.

\emph{\Af.} Let $s$ be the $\CA$-th smallest clock among the advanced registrants other than $i$, attained by
some advanced $j$ with density $w_je^{-w_js}$, and sum over $j$ as in the \Rf case. For $i\in\sA$ with
$X_i<s$, $i$ wins round 1, which gives a single-round term. Otherwise, $i$ wins round 2 iff fewer than $\CR$ of
the regular clocks and the advanced residual clocks $X_h-s$ lie below $X_i-s$. Put $y=e^{-s}$ and
$z=e^{-(X_i-s)}$. A regular $h$ lies below with probability $1-z^{w_h}$. An advanced $h\neq i,j$ lies
below $s$ with probability $1-y^{w_h}$, has its residual below with probability $y^{w_h}(1-z^{w_h})$, and
has it above with probability $(yz)^{w_h}$. The integration domain is the unit square. A regular $i$ is
handled likewise, with $u=e^{-X_i}$ in place of $z$.\qed

\subsection{Proposition~\ref{prop:lm}}
Let $F_n(t)=\frac1n\#\{j:X_j<t\}$. By the Glivenko--Cantelli theorem applied to each class,
$F_n\to F(t)=\sum_{d,\ell}m_{d\ell}(1-e^{-w_\ell t})$ uniformly almost surely. $F$ is continuous and strictly
increasing, so the empirical $\CR$-th order statistic converges almost surely to the unique $\tauR$ with
$F(\tauR)=\cR$. For round 2 under \Rf, let $F^{\sA}_n(t)$ be the empirical measure of advanced clocks below
$t$, which also converges uniformly to $F^{\sA}(t)=\sum_\ell m_{\sA\ell}(1-e^{-w_\ell t})$. The round-2 threshold
$T^n_{\sA}$ solves $F^{\sA}_n(T)-F^{\sA}_n(T^n_{\sR})=\cA$ up to $O(1/n)$, where $T^n_{\sR}\to\tauR$ is random. Uniform
convergence lets us evaluate at the random point, $F^{\sA}_n(T^n_{\sR})\to F^{\sA}(\tauR)$, so $T^n_{\sA}\to\tauA$,
the unique solution of the second equation. If the remaining advanced mass is at most $\cA$, every advanced
registrant left is selected and $\tauA=\infty$; the map from masses to $(\tauR,\tauA)$ in the extended reals is
continuous, including at this boundary, because $e^{-w\tauA}\to0$. The argument under \Af is the same with the
rounds swapped. Removing one registrant changes each count by at most one, so the threshold $T_i$ of a fixed
registrant converges to the same limit. By bounded convergence,
$\E[1-e^{-wT_i}]\to1-e^{-w\tau_d}$. The left-hand sides of the clearing equations are strictly increasing in
the unknown clock, so the solution is unique.\qed

\subsection{Proposition~\ref{prop:coinc}}
\emph{Monotonicity in the own weight.} Let $i,j$ have weights $w<w'$ and fix all other clocks. Exactly one
of them is selected only if the smaller of $X_i,X_j$ is below and the larger above certain thresholds that
depend on the other clocks (and, for two rounds, on degree, which we hold fixed by comparing registrants of the same degree).
The winner is then the one with the smaller clock. Given the unordered pair
$\{a<b\}$ of values, the likelihood ratio of $(X_i,X_j)=(a,b)$ versus $(b,a)$ is
$e^{(w'-w)(a-b)}<1$. So $j$ is more likely to hold the smaller value, and
$\Pr[j\text{ sel.},i\text{ not}]\ge\Pr[i\text{ sel.},j\text{ not}]$. Hence the selection probability
$g(\ell)$ of a registrant at level $\ell$ in round 1 is nondecreasing in $\ell$. The level-$\ell$ registrants
are exchangeable, so $g$ is well defined.

\emph{\Rf.} Round 1 selects $\CR$ registrants, so $\sum_\ell n_\ell\,g(\ell)=\CR$. First-order dominance of
the $\sA$ distribution by the $\sR$ distribution implies dominance by the pooled distribution. Since $g$ is
nondecreasing, $\frac1{|\sA|}\sum_{i\in\sA}g(\ell_i)\le\frac1n\sum_\ell n_\ell g(\ell)=\CR/n$, the uniform
probability. Because $|\sA|\ge\CR+\CA$, round 2 selects exactly $\CA$ advanced registrants in both lotteries.

\emph{\Af, large market.} Round 1 selects mass $\cA$ of advanced registrants in both lotteries. The
remaining advanced mass $m_{\sA\ell}e^{-w_\ell\delta}$ has a likelihood ratio relative to $m_{\sA\ell}$
that is decreasing in $\ell$, so it is dominated by $m_{\sA\ell}$ and hence by the regular distribution.
The round-2 selection probability $1-e^{-w_\ell\tauR}$ is increasing in $\ell$, and the argument of
the previous paragraph applies to the round-2 pool. In both lotteries the remaining advanced mass is
$m_{\sA}-\cA$ and the remaining regular mass $m_{\sR}$, so the uniform benchmark for the round-2 pool is the same.
Strictness follows from strict dominance and strictly increasing $g$. The latter holds when $0<\CR<n$ and
weights are distinct: then exactly one of $i,j$ is selected with positive probability, and the likelihood ratio
$e^{(w'-w)(a-b)}$ is strictly below 1.\qed

\subsection{Existence of equilibrium}
With finitely many types, a population profile is a point of the compact convex set
$\prod_\theta\Delta(\{b_\theta,\dots,L\})$. The clocks are continuous functions of the profile, because
they are the unique roots of clearing functions that are jointly continuous and strictly increasing in the
clock. Payoffs are continuous in the clocks. The best-response correspondence is therefore nonempty,
convex- and compact-valued and upper hemicontinuous, and Kakutani's theorem applies. The same holds for two
rounds. With a positive registration fee and an outside option, the argument is unchanged.\qed

\subsection{Lemma~\ref{lem:sc}}
$\frac{d}{d\tau}\ln(1-e^{-w\tau})=\frac{w}{e^{w\tau}-1}=\frac1\tau\varphi(w\tau)$ with
$\varphi(z)=z/(e^z-1)$ strictly decreasing, so $\ln R_{\ell\ell'}$ has derivative
$\frac1\tau[\varphi(w_\ell\tau)-\varphi(w_{\ell'}\tau)]>0$. The limits follow from l'H\^opital's rule.
Hence $\ln u(\ell,\tau)=\ln(1-e^{-w_\ell\tau})+\ln(v-k(\ell))$ has strictly decreasing differences in
$(\ell,\tau)$, and Topkis' theorem~\cite{topkis1978minimizing} gives the strong-set-order monotonicity in $\tau$.
If premia do not depend on $v$, then $\frac{\partial}{\partial v}\ln(v-k(\ell))=1/(v-k(\ell))$ is increasing in $\ell$,
so $\ln u$ has increasing differences in $(\ell,v)$.\qed

\subsection{Proposition~\ref{prop:sunk}}
With up-front premia, $\ell'$ is preferred to $\ell$ iff $D(\tau)=v(e^{-w_\ell\tau}-e^{-w_{\ell'}\tau})>k(\ell')-k(\ell)$, a
threshold independent of $\tau$. $D'(\tau)=v(w_{\ell'}e^{-w_{\ell'}\tau}-w_\ell e^{-w_\ell\tau})$ is positive iff
$e^{(w_{\ell'}-w_\ell)\tau}<w_{\ell'}/w_\ell$, i.e.\ iff $\tau<\tau^*_{\ell\ell'}$. So the set of clocks at which a type
prefers $\ell'$ is an interval around $\tau^*_{\ell\ell'}$. Below $\tau^*_{\ell\ell'}$, a lower clock (more upgrading by
others) shrinks the gain and makes upgrading less attractive (substitutes). Above it, the reverse holds
(complements).\qed

\subsection{Theorem~\ref{thm:lattice}}
Let $\tau^-$ be the clock when every type is at level $L$ and $\tau^+$ the clock when every type is at its
base level. For every profile $\alpha$, the induced clock $\tau(\alpha)$ lies in $[\tau^-,\tau^+]$, and
$\tau(\cdot)$ is nonincreasing in the pointwise first-order stochastic order of profiles, because
aggregate hazard $\sum_\theta\mu_\theta\E_{\alpha_\theta}[1-e^{-w_\ell\tau}]$ is increasing in levels.
Let $\beta^-(\tau)$ ($\beta^+(\tau)$) be the profile in which each type plays its lowest (highest) best
response, and $\Phi^\pm(\tau)=\tau(\beta^\pm(\tau))$. By Lemma~\ref{lem:sc}, $\beta^\pm$ are nonincreasing in
$\tau$, so $\Phi^\pm$ are nondecreasing self-maps of $[\tau^-,\tau^+]$. Tarski's theorem needs no continuity,
and neither does (c). By Tarski's
theorem~\cite{tarski1955lattice}, $\bar\tau=\sup\{\tau:\Phi^-(\tau)\ge\tau\}$ is a fixed point of $\Phi^-$, and
$\underline\tau=\inf\{\tau:\Phi^+(\tau)\le\tau\}$ is a fixed point of $\Phi^+$. Both are pure equilibria.

Let $(\tau,\alpha)$ be any equilibrium. Then $\beta^-(\tau)\le\alpha\le\beta^+(\tau)$, so
$\Phi^+(\tau)\le\tau\le\Phi^-(\tau)$, and hence $\underline\tau\le\tau\le\bar\tau$. This proves (a). For (b),
the envelope $V_\theta(\tau)=\max_\ell(1-e^{-w_\ell\tau})(v-k(\ell))$ is nondecreasing. For (c), take
$\tau_0=\tau^+$ and $\tau_{t+1}=\Phi^-(\tau_t)$. Then $\tau_1\le\tau_0$, and induction gives a nonincreasing
sequence bounded below by $\bar\tau$, since $\Phi^-$ is monotone and $\Phi^-(\bar\tau)=\bar\tau$. Levels
$\beta^-(\tau_t)$ are nondecreasing in $t$ and lie in a finite set, so they are eventually constant, and then so
is the clock: $\tau_{t+1}=\tau_t$ is a fixed point of $\Phi^-$ that is at least $\bar\tau$, hence equal to it. The
argument from level $L$ is symmetric.\qed

\subsection{Proposition~\ref{prop:multi}}
If everybody plays $\ell$, clearing gives $1-e^{-w_\ell\tau}=q$, i.e.\ $\tau=\xi/w_\ell$. A deviation to
$\ell'$ is unprofitable iff $(1-e^{-\xi w_{\ell'}/w_\ell})\rho\le1-e^{-\xi}$. If everybody plays $\ell'$, then
$\tau=\xi/w_{\ell'}$, and a deviation to $\ell$ is unprofitable iff $(1-e^{-\xi})\rho\ge1-e^{-\xi w_\ell/w_{\ell'}}$.
The two conditions read $\rho\le R_{\ell\ell'}(\xi/w_\ell)$ and $\rho\ge R_{\ell\ell'}(\xi/w_{\ell'})$. Since
$\xi/w_{\ell'}<\xi/w_\ell$ and $R_{\ell\ell'}$ is strictly increasing (Lemma~\ref{lem:sc}), the interval is nonempty.
At a clock $\tau_0$ in between with $R_{\ell\ell'}(\tau_0)=\rho$ every registrant is indifferent, and the mixture
that clears the market at $\tau_0$ is a third equilibrium. Both pure profiles give every registrant probability $q$,
and $k(\ell')>k(\ell)$ whenever $\rho<1$. As $w_{\ell'}/w_\ell\to\infty$, $R_{\ell\ell'}(\xi/w_{\ell'})\to0$ and
$R_{\ell\ell'}(\xi/w_\ell)\to1-e^{-\xi}=q$.\qed

\subsection{Proposition~\ref{prop:unique}}
With weights $1,2$, a type upgrades iff $(v-\Delta)/v\ge R_{12}(\tau)=1/(1+e^{-\tau})$, i.e.\ iff
$v\ge v^*(\tau)=\Delta(1+e^\tau)$. Here $v^*>2\Delta$ and $v^{*\prime}=v^*/(1+e^{-\tau})$. The clearing function
$S(\tau)=G(v^*)(1-e^{-\tau})+(1-G(v^*))(1-e^{-2\tau})$ is continuous and
\[
S'(\tau)=G(v^*)e^{-\tau}+2(1-G(v^*))e^{-2\tau}-g(v^*)\,v^*\,\frac{e^{-\tau}(1-e^{-\tau})}{1+e^{-\tau}}.
\]
Since $(1-e^{-\tau})/(1+e^{-\tau})<1$ and $v^*g(v^*)\le G(v^*)$, the negative term is smaller than the
first, and the second is positive unless $G(v^*)=1$, in which case $g(v^*)=0$. So $S$ is strictly increasing
and the equilibrium clock is unique. The profile is then determined up to the null set of indifferent
types.\qed

\subsection{Theorem~\ref{thm:dissip}}
In equilibrium, $P_i(w_\ell)(v-k)\ge P_i(w_b)v$ because deviating to $b$ is feasible and free. By the
threshold representation, $P_i(w_b)/P_i(w_\ell)\ge w_b/w_\ell\ge w_1/w_L$. In a single large-market draw,
$P(w)=1-e^{-w\tau}$ and $\tau\ge \xi/w_L$, because
$c=\sum\mu(1-e^{-w_\ell\tau})\le m(1-e^{-w_L\tau})$. Since $R_{b\ell}(\tau)\ge R_{1L}(\tau)$ and $R_{1L}$ is
increasing, $k/v\le1-R_{1L}(\xi/w_L)=1-(1-(1-q)^{w_1/w_L})/q$. For identical registrants with levels $\{1,L\}$
and $\rho=R_{1L}(\xi/w_L)$, the lower end of the interval in Proposition~\ref{prop:multi}, ``all at $L$'' is an
equilibrium in which every winner pays exactly this share.\qed

\subsection{Proposition~\ref{prop:static}}
(a) Levels can only rise from base, so the equilibrium profile dominates the base profile, and the clearing
clock of a single draw, or of round 1 under \Rf, is lower. A registrant that stays at level $\ell$ wins with
probability $1-e^{-w_\ell\tau}$, which is increasing in $\tau$. In the round-2 equation of \Rf the
left-hand side is decreasing in $\tauR$ and increasing in $\tauA$, so a fall of $\tauR$ caused by regular
upgrades also lowers $\tauA$. Experiment E6 (Appendix~\ref{app:exp}) finds no exception. (b) By Lemma~\ref{lem:sc},
chosen levels, and hence selection probabilities $p(v)$, are nondecreasing in $v$; types with different values
are never indifferent between the same pair of levels at the same clock, because $\rho(v)$ is strictly increasing
in $v$ when $k(\ell')>k(\ell)$, so mixing does not break monotonicity. By Chebyshev's sum
inequality, $\E[p(v)v]\ge\E[p(v)]\E[v]=q\E[v]$, the uniform lottery's expected value of selected hires.\qed

\subsection{Proposition~\ref{prop:poa}}
In a single draw, $\tau\ge \xi/w_L$ with $\xi=-\ln(1-q)$ (proof of Theorem~\ref{thm:dissip}). Every
registrant plays a level with weight at least $w_1$, so it is selected with probability at least
$1-e^{-w_1\xi/w_L}=1-(1-q)^{w_1/w_L}$. The first-best value, the sum of the largest values of total mass
$q$, is at most $\sum_iv_i$ (with masses as weights). Tightness: let a mass $\eta$ of registrants have value
$1$, base level $1$ and prohibitive premia, and a mass $1-\eta$ have value $\varepsilon$ and base level $L$.
The first best is at least $\eta$ for $\eta\le q$. As $\eta\to0$, the clock tends to $\xi/w_L$, and the
equilibrium value tends to $\eta(1-(1-q)^{w_1/w_L})+O(\varepsilon)$. For the uniform lottery, every
registrant is selected with probability $q$, which gives a guarantee of $q$, tight by the same instance.
Since $(1-q)^{w_1/w_L}\ge1-q$, the weighted guarantee is smaller.\qed

\subsection{Proposition~\ref{prop:algo}}
Each of the $K\binom{L+1}{2}$ (type, pair) indifference clocks is found by bisection to precision
$\varepsilon$ in $O(\log(1/\varepsilon))$ steps; uniqueness follows from Lemma~\ref{lem:sc}. Sorting takes
$O(KL^2\log(KL))$. Sweeping the sorted breakpoints, we recompute the best responses of all types indifferent at a
breakpoint (numerically coincident breakpoints are merged and handled jointly) just past it; breakpoints between two options neither of which is a best response change nothing and are
skipped. Updating the level masses $M$ costs $O(L)$ per breakpoint, and each evaluation of $S$ inside a bisection
costs $O(L)$. If a type is indifferent among three or more levels at one clock, its breakpoints for the
corresponding pairs coincide and are processed together; any mixture over the tied levels is admissible.
On each open interval $S$ is strictly increasing, so a root exists iff $S$ changes sign between the
endpoints, and it is found by bisection. At a breakpoint, $S$ takes every value between its left and right
limits (mixing by the switching type), so $c$ lies in this interval iff there is an equilibrium at the
breakpoint, with mixing weight obtained linearly.\qed

\section{Experimental Details}\label{app:exp}

\paragraph{Code.} The accompanying Python package contains the following modules.
\texttt{lottery.py} implements the exact DP, the full-scale quadrature of~\eqref{eq:integral}, the
large-market clocks and Monte Carlo simulation, both key-based and literal draw-by-draw.
\texttt{equilibrium.py} implements the sweep and the nested two-round solver. \texttt{calib.py} and
\texttt{metrics.py} build the calibrated population and compute outcomes. Experiments E1--E8 regenerate
every number and figure (\texttt{python run\_all.py}; about 18 minutes on a laptop); the scripts \texttt{r1}--\texttt{r4}
produce the additional checks reported below.

\paragraph{Validation.} On a 12-registrant instance, the exact rational DP, $4\cdot10^4$ literal sequential
draws and $2\cdot10^5$ key-based draws agree to within Monte Carlo error under both orders. The
quadrature agrees with the DP to $10^{-13}$ for $n\le200$.

\paragraph{Discretization.} Types are quantiles of the surplus distribution and are therefore atoms. Near a
breakpoint an atom can create a cluster of nearly identical equilibria. With 120 quantiles per cell we
observed one such cluster at $\bar\sigma=0.378$: three equilibria whose clocks differ by less than
$2\cdot10^{-4}$. It disappears with 121, 200, 400 or 800 quantiles. With threshold premia such clusters
appear at a few grid points (clocks within $10^{-4}$), and each one we examined disappears when the grid is refined or
its size changed by one. Our code therefore also reports the number of \emph{distinct} equilibria, merging
equilibria whose clocks differ by less than $0.1\%$; ``unique'' in the main text refers to this count, and every
calibrated scenario and sweep point has exactly one. The mean-gap sweep uses 400 quantiles and the threshold
sweep a $161\times12$ grid. The mean-gap and threshold tables use 200 quantiles and a $100\times10$ grid,
respectively.

\paragraph{Threshold premia.} The level thresholds are $\vartheta_1=W_1-(W_2-W_1)/2$, $\vartheta_{\ell}=(W_{\ell-1}+W_\ell)/2$
for $\ell=2,3,4$, and $\vartheta_5=W_4+(W_4-W_3)/2$, where $W_\ell$ are the level means of RIA Table~15. A registrant at
base $b$ has current wage $\vartheta_b+u(\vartheta_{b+1}-\vartheta_b)$ with $u$ uniform (10 quantiles). Its premium for level $\ell>b$ is
$\vartheta_\ell$ minus its current wage. The FY2027 anchor with threshold premia uses a coarser grid ($40\times5$) for the
search and the full grid for the reported equilibrium.

\paragraph{Sensitivity.} With mean-gap premia at $\bar\sigma=0.5$, varying the dispersion of surplus rates changes attenuation
from 27.4\% (log-s.d.\ 0.4) to 37.1\% (1.2). Processing the reserve first (\Af) gives 31.6\% (vs.\ 31.4\%).
A post-selection fee of \$103,265 on every cap petition, as proposed in August 2026~\cite{dhs2026fee}, reduces upgrading
from 26\% to 16\% and attenuation to 19.3\%. A fee $F$ paid on winning lowers the net-value ratio to
$\rho=(v-F-k(\ell'))/(v-F-k(\ell))$, which makes upgrading less attractive. The fee also lowers participation, which
raises the clock and weakens the incentive further. Making every value a multiple
of the average wage (value unrelated to the base level) raises attenuation to 39.1\% (mean gaps) and 45.6\%
(thresholds); static weighting then adds nothing to the value of selected hires, while the equilibrium adds
13.6\% and 11.1\%.

\paragraph{Finite-market order comparison (E7).} We draw 0--3 registrants for each of the eight (level, degree)
classes in 322 instances and 3--6 in 35 further instances ($24\le n\le41$), with random quotas $\CR+\CA\le n$, and
compute the expected number of advanced-degree selections under both orders with the exact DP. In all 357
instances \Rf selects at least as many as \Af (smallest difference $-4\cdot10^{-15}$, rounding error, in an instance
where everybody is selected).

\paragraph{Finite-lottery equilibrium check (E8).} For the $n=3{,}000$ sample of the learning experiment, we fix
every registrant at its computed equilibrium level and simulate 6,000 draws of the finite two-round lottery. In
each draw we compute every registrant's threshold $T_i$ from the others' clocks (Lemma~\ref{lem:clocks}), which
gives unbiased estimates of $P_i(w_\ell)=\E[1-e^{-w_\ell T_i}]$ for all four levels at once. No registrant's
estimated payoff rises by switching level. Both payoffs in a comparison use the same simulated $T_i$, so we use the
paired standard error; every margin then exceeds three standard errors. On ten further samples ($\bar\sigma$ of $0.15$,
$0.3$ and $1$, threshold premia, two other seeds, and $n=1{,}000$ and $10{,}000$), the largest gain from changing
level, at the upper end of a three-standard-error interval, is $0.012\%$ of the value of a hire. The estimated probabilities differ from the
large-market ones by at most $3.0\cdot10^{-4}$ over 12,000 estimates with median standard error
$1.3\cdot10^{-4}$, consistent with simulation noise.

\paragraph{Completeness of the two-round search (R1).} Independently of the sweep, we enclose all equilibria by branch and
prune on boxes of clock pairs $(\tauR,\tauA)$. By Lemma~\ref{lem:sc}, each type's admissible levels in a box, including
those used in mixed equilibria, form a range, which bounds the clocks that any admissible profile can induce. A box that
its induced clocks miss contains no equilibrium and is discarded; the others are narrowed and split. For all 8
scenarios of Table~\ref{tab:eq} and all 44 points of Figure~\ref{fig:sweep}, every equilibrium lies within relative distance
$3\cdot10^{-5}$ of the reported clocks, and attenuation varies by at most $0.01$ percentage points.

\paragraph{Sources of attenuation (R3).} One more step buys the largest gain in odds at the bottom, while it costs a similar
share of the wage at every level, so upgrading concentrates at low base levels. With mean gaps at $\bar\sigma=0.5$,
letting only level-I registrants upgrade gives an attenuation of $29.9\%$ (all: $31.4\%$), only level II $3.6\%$ and
only level III $-1.5\%$. We also let values scale as $W^{1+\gamma}$ with $\gamma\in\{-1,1,2,3\}$, halved and doubled the
level-IV premium, and moved wages within their bands. Attenuation is positive in all 48 specifications, from $3.4\%$ to
$78.2\%$.

\paragraph{Large employers (R4).} An employer holding 1\%, 3\% or 5\% of all registrations, spread over all types,
that internalizes its effect on both clocks best-responds by lowering the level of $0.3$--$3.2\%$ of its registrations.
It gains at most $0.024\%$ of its payoff, and market attenuation moves by at most $0.12$ percentage points.

\paragraph{Breakpoint precision.} Indifference clocks are located by 90 bisection steps in the log clock, far below
the $0.1\%$ tolerance used to merge near-duplicate equilibria, so merging never joins equilibria that the
bisection separates only by rounding.

\paragraph{FY2027 anchor.} Secondary reports of a USCIS post, which we could not access directly, give 211,600
registrations for the first weighted season, and 71.5\% of selected beneficiaries held advanced degrees and 17.7\% of
selected registrations were at level I. The \$100,000 fee proclamation of September 2025 exempts change-of-status
petitions, mostly students, so the pool shifted toward advanced degrees and composition and behavior are
confounded. Assuming FY2026's number of selections and within-degree base-level mix, the pool's advanced-degree
share and $\bar\sigma$ are exactly identified by the two moments. The fit gives a 64.8\% advanced-degree pool. The
static model at this pool predicts a 21.4\% level-I share, so matching 17.7\% requires some upgrading:
$\bar\sigma\approx0.23$ with mean gaps (5\% of registrants upgrade, attenuation 7.6\%) or $\bar\sigma\approx0.06$ with
thresholds (8\%, 4.1\%). The fit is similar with 100,000 selections. The gap from 21.4\% could equally reflect shifts
in the within-degree level mix, which registration-level wage data would separate.

\paragraph{Monotonicity experiment (E6).} We draw level distributions from a Dirichlet$(1,1,1,1)$
distribution, masses from $U[0.2,2]$ and quotas at random, and move a mass of up to $0.05$ of one degree group up
one level. An instance is valid when the reserve round does not exhaust the advanced-degree pool (finite
$\tauA$). Under \Rf, $\tauA$ rose after advanced upgrades in 2,215 of 18,825 valid instances. Under \Af, $\tauR$
rose after advanced upgrades in 125 of 20,000. No other clock ever rose.

\paragraph{Learning.} Hedge uses step size $0.5$ on payoffs normalized by each registrant's largest net
value, for 1,500 rounds. EXP3 uses exploration $\gamma=0.05$ and step size $0.02$, for 6,000 rounds. Each
round runs the actual finite two-round lottery with $\CR=803$ and $\CA=247$ among $3{,}000$ registrants. The
homogeneous experiment uses $q=0.35$ and $\rho$ at the midpoint of the interval of
Proposition~\ref{prop:multi} for levels I and IV. The initial logit of level IV is $-2$, $0$ or $+2$.

\paragraph{Learning robustness.} In the calibrated instance, Hedge with step sizes $0.1$, $0.5$ and $2$, from a
neutral start or with initial logit $+3$ on level IV, ends within $\ell_1$ distance $0.015$ of the equilibrium level
distribution after 1,500 rounds. The exception is step size $0.1$ from the high start, which is slower
($0.068$). In the homogeneous instance, placing $\rho$ at nine points from $10\%$ to $90\%$ of the interval, Hedge
from a neutral start ends at the low equilibrium for $10\%$ and $25\%$ and in the rat race for $30\%$, $35\%$, $40\%$,
$45\%$, $50\%$, $75\%$ and $90\%$.

\fi

\end{document}